\documentclass[sigconf,screen]{acmart}
\usepackage[utf8]{inputenc}
\usepackage{array}

\copyrightyear{2027}
\acmYear{2027}
\setcopyright{cc}
\setcctype{by-nc-nd}
\acmConference[CHI '27]{Proceedings of the 2027 CHI Conference on Human Factors in Computing Systems}{May 10--14, 2027}{Pittsburgh, PA, USA}
\acmBooktitle{Proceedings of the 2027 CHI Conference on Human Factors in Computing Systems (CHI '27), May 10--14, 2027, Pittsburgh, PA, USA}
\acmDOI{10.1145/3856830.3876703}
\acmISBN{979-8-4007-3071-9/2027/05}

\definecolor{teaserblue}{HTML}{236DB2}
\definecolor{teaserorange}{HTML}{B86B00}
\definecolor{teaserpink}{HTML}{C23872}

\AtBeginDocument{%
  }

\begin{document}

\title[Edited, Rejected, Remembered\ldots]{Edited, Rejected, Remembered:
Conversation and Photo Editing with Generative AI in Everyday Remembering}

\author{Yufeng Wu}
\orcid{0009-0005-6537-7161}
\affiliation{%
  \department{School of Computer Science}
  \institution{University of Technology Sydney}
  \city{Sydney}
  \state{NSW}
  \country{Australia}}
\email{yufeng.wu-2@student.uts.edu.au}

\author{Qing Li}
\orcid{0009-0005-7519-5118}
\affiliation{%
  \department{School of Computer Science}
  \institution{University of Technology Sydney}
  \city{Sydney}
  \state{New South Wales}
  \country{Australia}}
\affiliation{%
  \department{Quality and Usability Lab}
  \institution{Technische Universität Berlin}
  \city{Berlin}
  \country{Germany}}
\email{Qing.Li-6@student.uts.edu.au}

\author{Elise van den Hoven}
\orcid{0000-0002-0888-1426}
\affiliation{%
  \department{Materialising Memories \& Visualisation Institute}
  \institution{University of Technology Sydney}
  \city{Sydney}
  \state{NSW}
  \country{Australia}}
\email{elise.vandenhoven@uts.edu.au}

\author{A. Baki Kocaballi}
\orcid{0000-0002-8328-5317}
\affiliation{%
  \department{School of Computer Science}
  \institution{University of Technology Sydney}
  \city{Sydney}
  \country{Australia}}
\email{baki.kocaballi@uts.edu.au}

\begin{abstract}
Personal photographs are not only records of past experiences but objects
people repeatedly revisit, discuss, and reinterpret. As AI assistants bring
conversation and generative editing together around these photographs, we
ask how the two become connected in everyday remembering and what remains
after the interaction ends. We developed Memologue, a phone-based application
combining real-time voice conversation and participant-authorised photo
editing, and deployed it with 12 adults for seven days, followed by reflection
interviews two weeks later. Conversation and editing were selectively
connected: discussion sometimes informed visual changes, and generated
versions could prompt further reflection. Yet version preference, later
association, and source attribution did not always align. Even rejected edits
could remain part of what the original photograph later brought back, while
generated details could remain prominent despite being recognised as
AI-produced. We derive implications for supporting reversible exploration
and evaluating conversational GenAI photo editing for remembering beyond image retention.
\end{abstract}



\hypersetup{
  pdftitle={Edited, Rejected, Remembered:
    Conversation and Photo Editing with Generative AI in Everyday Remembering},
  pdfsubject={Human-centered computing -> Empirical studies in HCI}}

\begin{teaserfigure}
  \centering
  \includegraphics[width=0.6016\textwidth]{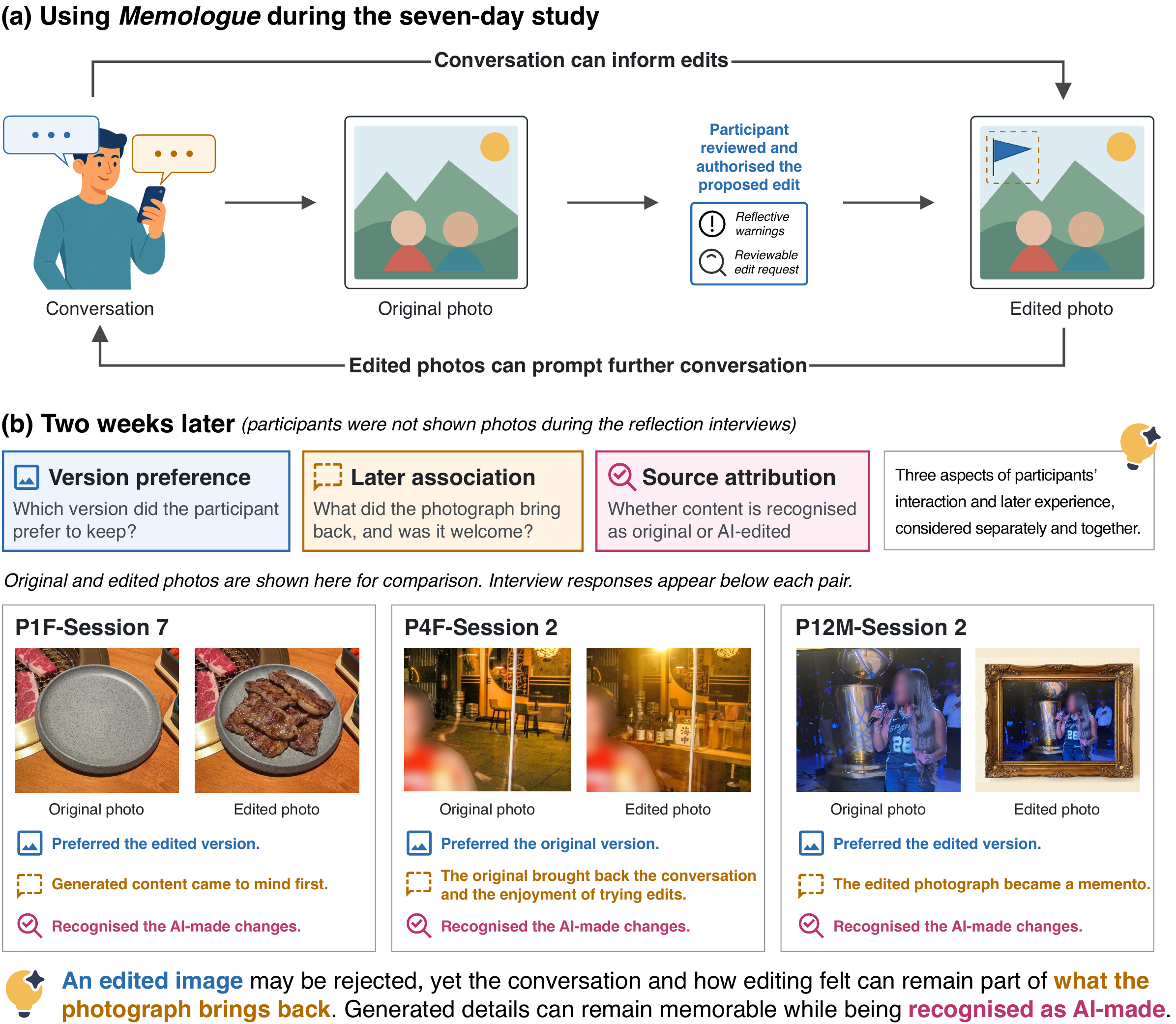}
  \caption{\textbf{Conversation, editing, and later remembering with Memologue.}
  \textbf{(a)} Conversation could inform proposed edits, which participants
  reviewed and authorised; edited photographs could prompt further conversation.
  \textbf{(b)} Three cases bring together \textcolor{teaserblue}{version preference},
  \textcolor{teaserorange}{later association}, and
  \textcolor{teaserpink}{source attribution} as distinct aspects of
  participants' interaction and later experience. Reflection interviews were
  conducted without displaying photographs.}
  \Description{Two panels arranged vertically. Panel A shows conversation
  around an original photograph, review and authorisation of an edit, and
  an edited photograph with an added flag. The review box contains reflective
  warnings and a reviewable edit request. A return arrow shows the edited
  version prompting further conversation. Panel B, labelled Two weeks later,
  uses blue for version
  preference, orange for later association, and pink for source attribution.
  No photographs were shown to participants during the reflection interviews.
  For readers, each column pairs an original photograph with an edited version
  and summarises the participant's interview responses below. P1F-S7 prefers the
  edited barbecue photograph and recalls the generated meat first. P4F-S2
  prefers the original bus-stop photograph, which brings back conversation
  and enjoyment of trying edits. P12M-S2 prefers the framed basketball
  photograph and regards it as a memento. All three identify the changes as
  AI-made. The closing text explains that even after an edited image is
  rejected, the original photograph can bring back the conversation and how
  it felt to try the edit. Generated details can remain memorable even when
  recognised as AI-made.}
  \label{fig:teaser}
\end{teaserfigure}

\maketitle

\section{Introduction}
\label{sec:introduction}

AI assistants are increasingly designed to help people carry out a wide
range of everyday activities through ongoing conversation. People can
talk through their ideas, ask the assistant to act, and continue guiding
its work through spoken conversation as those activities unfold
\cite{apple2026siriai}. In personal albums, Google Photos supports spoken
editing requests and lets people ask questions and request changes around
a selected photograph within its Ask interaction
\cite{google2025conversationalediting,google2026askphotos}.
These capabilities are being combined to support everyday photo tasks.
Yet their availability in albums that people use to revisit the past
leaves open how their combined use should be designed and evaluated for
personal remembering.

A personal photograph represents a fragment of an experience: one moment,
viewpoint, and frame, while much of its sensory, emotional, and narrative
context stays outside the image \cite{bate2010memory,fawns2023cued}.
Remembering develops through relationships between internal recollection
and external cues, shaped by the technologies through which people access
and use them \cite{vandenhoven2008informing,hutmacher2024amedia,
eliseev2021externalizing}. What a photograph means also develops through
subsequent conversations, experiences, and occasions of viewing
\cite{frohlich2013rediscovery,odom2014photobox,chen2023chronoscope}.
An assistant that can discuss and edit a photograph therefore participates
both in exploring what it means to a person and in changing a material
through which that person may return to the past.

Human-computer interaction (HCI) research has examined several ways for
generative AI (GenAI) to support these activities. Conversational systems
retrieve personal photographs and prompt or adapt reflection
\cite{jeung2024unlocking,xu2024memoryreviver,xygkou2024mindtalker,
song2025exploreself}, while other systems use conversation to generate
supplementary scenes or videos
\cite{li2025remverse,gajula2026remivoice}.
Wu et al.~\cite{wu2026happy} showed that participant-directed generative
editing can itself become a remembering experience, giving felt or
symbolic associations visual form. Multimodal editing research has
examined how people specify and refine intended visual changes
\cite{manuvinakurike2018conversational,helbling2024point,
shen2026interaction}. These strands have largely been studied separately, leaving open
how spoken recollection and generative photo editing interact during repeated,
self-directed use. In particular, it remains unclear when remembered details
stay in conversation, when people choose to turn them into visual changes,
and how generated versions can prompt further reflection.

Photographs also remain part of people's lives after an interaction ends.
Editing and reviewing photographs can influence subsequent recall
\cite{henkel2020editing}, and viewing AI-edited images can increase false
recollections \cite{pataranutaporn2025synthetic}. These findings make
people's judgments about the origins of remembered content an important
consideration \cite{johnson1993source}. Beyond experimental studies of recall accuracy, less is known about
what people's own photographs later bring to mind after they have discussed and
edited them with AI. Addressing these gaps matters for HCI. It extends accounts
of personal photography such as PhotoUse~\cite{broekhuijsen2017photouse} to
consider how a photograph's role in remembering develops through conversational
editing. It can also inform safeguards that let people decide when a spoken
recollection becomes a visual change, and help researchers evaluate reflective
systems~\cite{baumer2015reflective} by considering both the visual result and
what the photograph later evokes. We therefore ask:

\textbf{RQ1.} How do people engage in conversation and generative photo
editing as a combined capability in everyday photo-based remembering?

\textbf{RQ2.} How do people later experience and make sense of those
personal photographs?

To draw on established ways of guiding photo-based remembering, we held
a workshop with five reminiscence therapy practitioners. Their practices
informed the conversational design of Memologue, a phone-based application
for everyday photo-based remembering. Users can speak with the agent in
real time and ask it to edit their photographs during the conversation
(Figure~\ref{fig:teaser}). Safeguards include reflective warnings, edit
requests that users can review and revise before authorisation, and
switching between original and edited versions. We deployed Memologue
with 12 adults over seven days, yielding 58 photo sessions, followed by
reflection interviews approximately two weeks later. We combined
descriptive summaries of system use with reflexive thematic analysis
drawing on conversation logs, interview transcripts, and post-session
questionnaire responses.

Participants expanded and redirected conversations beyond the photograph.
In 25 of the 57 sessions with edit requests, at least one request drew on
preceding conversation. Two weeks later, some participants said that details they knew the AI
had added still stood out in memory. Participants also recalled what they
had enjoyed or found unsettling about trying edits they had rejected.

This paper makes three contributions. First, we contribute Memologue, an
expert-informed prototype, and a seven-day field study showing how people
negotiate the boundary between conversation about past experiences and generative editing in
everyday use. We trace why participants requested edits, how they revised
proposed instructions, and how generated versions prompted further conversation.
Second, we build on PhotoUse's account of editing within
curating~\cite{broekhuijsen2017photouse,wu2026happy} by distinguishing an
edit's initial purpose from what the photograph later brings to mind. Version preference, later association, and
source attribution could diverge. Even when participants rejected an edit, the
experience of trying it could become part of what the unchanged original
photograph later brought to mind. Third, we derive design and evaluation
implications for conversational GenAI photo editing for everyday remembering.
Designers can give people control over what they change, how they proceed
after an unwelcome edit, and what they preserve. Evaluation can extend beyond
the immediate result to the associations people welcome or find troubling
when they revisit the photograph.

\section{Related Work}
\label{sec:related-work}

We review how personal photographs gain meaning through use, how GenAI
supports conversation and editing around photographs, and how photographic
activities shape later remembering.

\subsection{Personal Photographs in Everyday Remembering}
\label{sec:rw-photographs}

We use \textit{remembering} as the broader term for bringing past experience
to mind, including when people draw on it to answer a present question or
guide a decision~\cite{bluck2003autobiographical}. \textit{Reminiscing} is one
form of autobiographical remembering in which people revisit episodes from
their own lives, privately or with others~\cite{bluck1998reminiscence,westerhof2010reminiscence}.
Reminiscing often serves specific emotional or social purposes, such as
reliving how a moment felt or reconnecting with someone by recalling a
shared experience~\cite{sellen2010beyond,peesapati2010pensieve}.
This study concerns remembering with personal photographs more broadly: how
people engage with a photograph through conversation and editing, and what
it later brings to mind. We reserve \textit{reminiscence} for the therapeutic
practice that informed our design and for prior work that uses the term.

Remembering with personal photographs involves personal recollection alongside
social and material resources: the image, others present during remembering,
photo-viewing interfaces, and related materials such as other photographs or
keepsakes. Fawns~\cite{fawns2020blended} situates this distributed activity
within a history of taking, organising, viewing, and sharing photographs.
Hutmacher et al.~\cite{hutmacher2025mediated} similarly observed people moving
between internal recollection and digital records during autobiographical
remembering. Through display, storytelling, and repeated viewing, photographs
acquire meanings and associations that extend beyond the occasion on which
they were taken \cite{vanhouse2011personal,petrelli2010family}.
Broekhuijsen et al.'s~\cite{broekhuijsen2017photouse} PhotoUse framework groups
photographic activities into accumulating, curating, retrieving, and
appropriating, situating editing within curating while recognising their
individual, social, and utilitarian purposes.

Conversation contributes to these later associations.
Fawns~\cite{fawns2023cued} reports how a participant, after a conversation with
her mother, came to interpret her graduation photograph through her father's
awkwardness in the academic setting. The photograph acquired an association
through the later conversation rather than from the depicted event alone.
Other forms of reuse also develop a photograph's meaning: rediscovered family
collections acquired new value \cite{frohlich2013rediscovery}, while
Photobox~\cite{odom2014photobox} and
Chronoscope~\cite{chen2023chronoscope} explored ways of returning photographs
to everyday attention through slow or unexpected presentation. What a
photograph later brings to mind can therefore include experiences of
discussing and using it, even when its visual content remains unchanged.

\subsection{GenAI Conversation and Editing around Personal Photographs}
\label{sec:rw-conversation-editing}

AI systems support remembering through conversation and visual
generation~\cite{zhang2026memory}. Conversation-centred systems support
photo retrieval and description~\cite{jiang2017visualmemory,wang2024goodtimes},
prompt recollection~\cite{xu2024memoryreviver,jeung2024unlocking}, explore
AI companionship and agent personas~\cite{xygkou2024mindtalker,sun2025chorus},
and help therapists plan and guide sessions~\cite{xu2026remiassist}.

Other systems generate supplementary materials. Rememo helps therapists
create culturally relevant images~\cite{seah2026rememo}, RemVerse combines
conversation with generated visuals in virtual reality~\cite{li2025remverse},
and RemiVoice uses voice to create images and videos~\cite{gajula2026remivoice}.
Generative photo editing changes the personal photograph itself.

Wu et al.~\cite{wu2026happy} describe \textit{constructive PhotoUse} in a study
using guided editing tasks and subsequent interviews. Participants gave visual
form to remembered experiences, and editing itself could become a remembering
activity.

Beyond remembering, interaction research examines how people express and
refine what they want a system to produce
\cite{riche2025aiinstruments,park2026gulfs,peng2026designtrace}. Point and
Instruct~\cite{helbling2024point} and Interaction-Augmented
Instruction~\cite{shen2026interaction} examine how textual instructions and
graphical actions jointly specify intended changes. In slide creation,
Intent Tagging~\cite{gmeiner2025intenttagging} showed how interactive
suggestions helped people discover and refine their creative intentions.
Clark and Brennan~\cite{clark1991grounding} describe grounding as
collaboratively establishing understanding sufficient for the collaborators'
current purpose. Together, these studies motivate examining how participants
and a conversational agent establish intended visual changes, and how this
process unfolds around personal photographs during repeated, self-directed
use.

\begin{figure*}[!tp]
  \centering
  \includegraphics[width=0.93\linewidth]{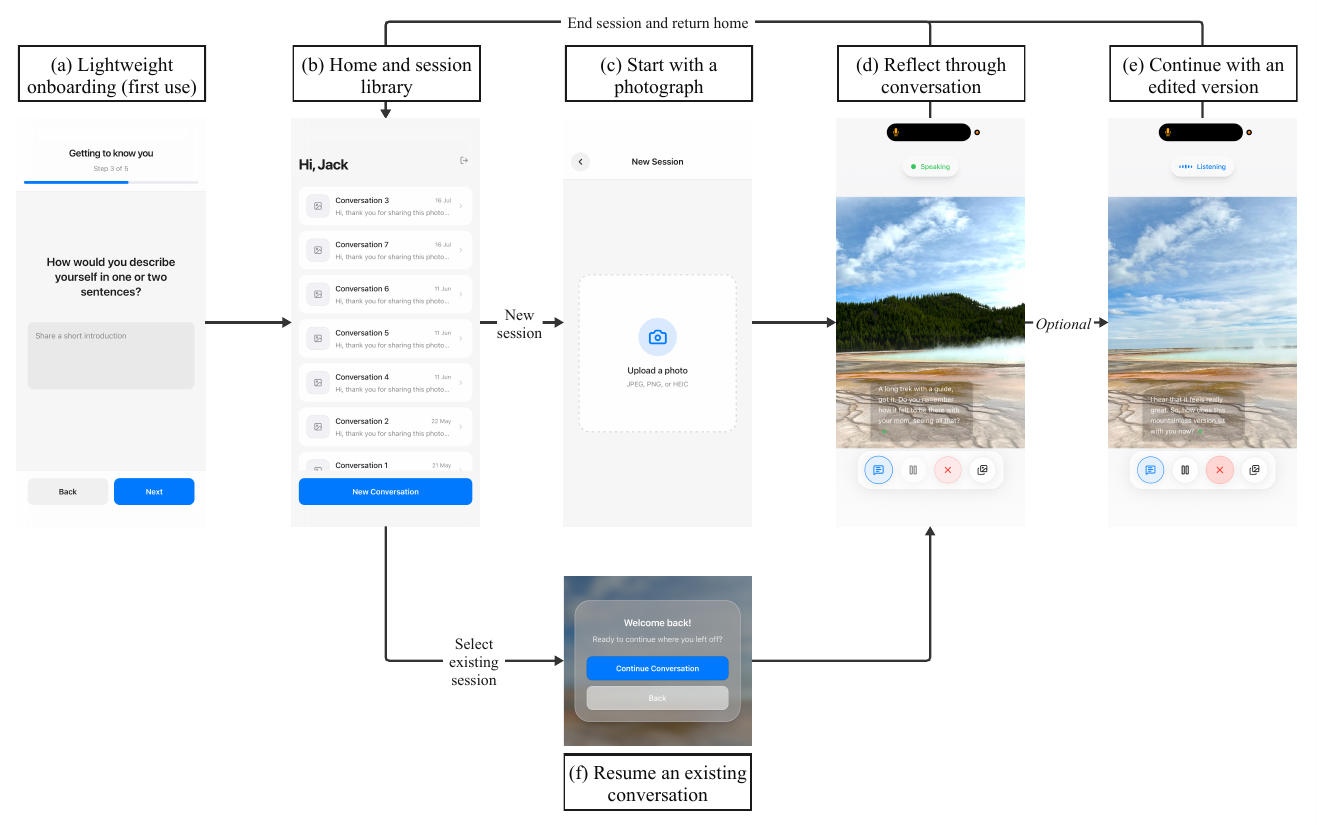}
  \caption{Memologue's main interaction flow. Participants can begin with a new
  photograph or resume an existing session. Conversation forms the session
  backbone; participants can decline an editing invitation or continue around a
  selected edited version.}
  \Description{Six phone interface screenshots show onboarding, a library of
  previous photo sessions, photograph selection, voice conversation,
  optional editing, and the resumption of an existing conversation.}
  \label{fig:system-overview}
\end{figure*}

\subsection{Personal Photographs After GenAI Interaction}
\label{sec:rw-after}

Reviewing and editing photographs can shape later remembering. Henkel and
Milliken~\cite{henkel2020editing} found that cropping could improve memory
for objects remaining in the image, with effects varying across editing and
review conditions. St. Jacques and Schacter~\cite{stjacques2013modifying}
showed that photographs used to reactivate a museum visit strengthened
memory for experienced events but also increased false recognition of
events depicted in subsequently viewed photographs. Extending this concern
to generative media, Pataranutaporn et al.~\cite{pataranutaporn2025synthetic}
reported increased false recollection following exposure to AI-edited
images and generated videos.

People also make judgments about where remembered information originated.
Johnson et al.~\cite{johnson1993source} describe these processes as source
monitoring. In human-AI writing, Zindulka et al.~\cite{zindulka2026memorygap}
found that AI involvement reduced source-attribution accuracy one week later,
particularly when human and AI contributions were mixed. Recognising
fabrication, however, does not necessarily eliminate its influence.
Clark et al.~\cite{clark2012nonbelieved} found that some participants retained
memory-like experiences of fabricated actions after debriefing had reduced
their belief that those actions occurred. Nash~\cite{nash2018changing}
similarly found small shifts in some beliefs about public events after
viewing doctored photographs, including when the manipulation was explicitly
labelled or visibly implausible.

Building on this work and Section~\ref{sec:rw-photographs}, we examine
what photographs bring to mind after GenAI conversation and editing,
wheth\-er those associations are welcome, and how they relate to version
preference and source attribution.

\section{Memologue: System Design and Implementation}
\label{sec:prototype}

Memologue is a photograph-centred, voice-first GenAI web application used on
participants' own smartphones (Figure~\ref{fig:system-overview}). Each photo
session centres on a participant-selected personal photograph, around which the
application combines conversation and participant-authorised editing.
Conversation forms the backbone of each photo session: participants can decline
a neutral editing invitation, initiate an edit themselves, and continue
conversing around the version they select. The name combines \textit{memory} and
\textit{dialogue}; we use \textit{Memologue} for the application and \textit{the
conversational agent} (or \textit{the agent}) for its voice interface. Gemini models support live
conversation, text-only context and edit-request extraction, and photo editing.
Appendix~\ref{app:model-configuration} reports their configurations and inputs.

\begin{figure*}[!tp]
  \centering
  \includegraphics[width=\linewidth]{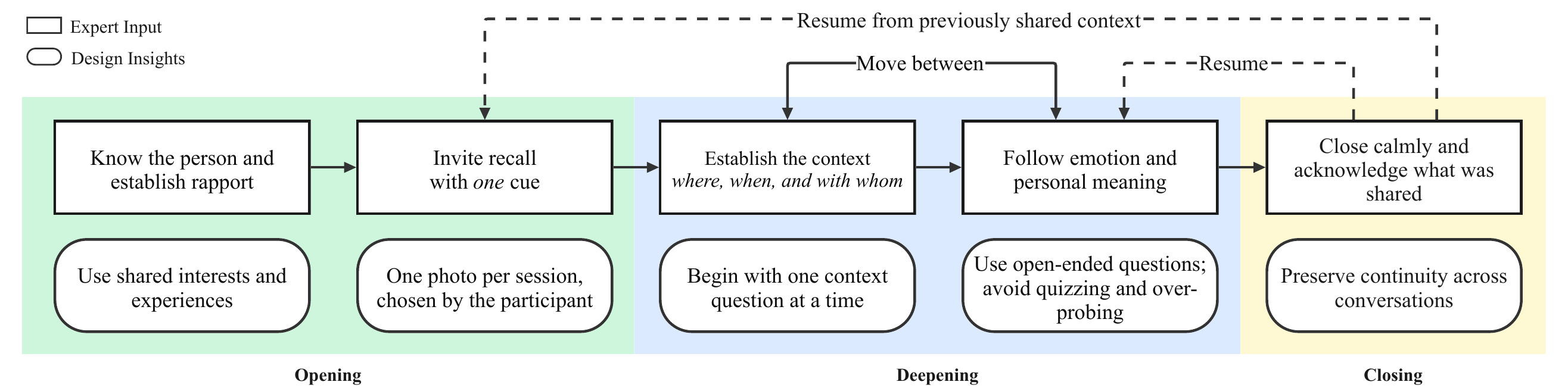}
  \caption{From reminiscence practice to Memologue's conversational design.
  The upper row summarises practitioner approaches to opening, deepening, and
  closing a conversation; the lower row translates them into design
  considerations for the agent's questions and responses during everyday
  remembering. Solid and dashed arrows indicate continuity within and across
  conversations, respectively.}
  \Description{A two-row flow diagram divided into opening, deepening, and
  closing phases. The upper row progresses from knowing the person and
  establishing rapport, through a photograph and contextual questions, to
  emotion, personal meaning, and calm closure. The lower row presents design
  considerations including using shared interests and experiences, one participant-chosen
  photograph, one context question at a time, avoiding quizzing and
  over-probing, and supporting continuity across conversations.}
  \label{fig:expert-workshop-scaffold}
\end{figure*}

\begin{figure*}[!tp]
  \centering
  \includegraphics[width=\linewidth]{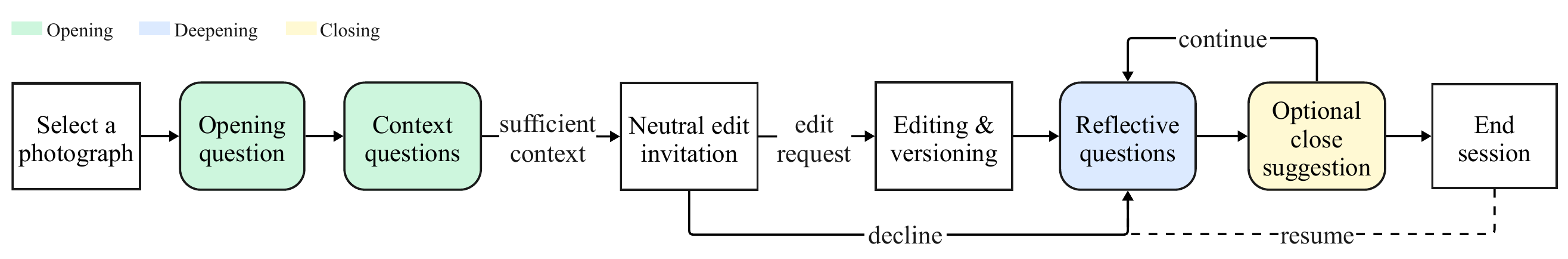}
  \caption{Conversation flow and guarded transitions in Memologue. After basic
  context has been established, the controller queues a neutral editing
  invitation; participants can decline it, request an edit, pause, or end at any
  time. Solid paths indicate movement within a session, and the dashed path
  indicates resumption.}
  \Description{A flow diagram begins with photograph selection, followed by an
  opening question and context questions. After sufficient context, the
  conversational agent offers optional editing. Declining leads to reflective
  questions, while an edit request enters editing and versioning before reflection continues.
  Participants can continue, close, and later resume the session.}
  \label{fig:conversation-flow}
\end{figure*}

\subsection{Design Rationale and Recommendations}
\label{sec:design-rationale}

Reminiscence therapy (RT) uses familiar materials, including photographs, to
support conversation about past experiences \cite{woods2018reminiscence}.
This offered a starting point for designing conversations around personal
photographs in everyday life. Memologue introduced two changes to that
practice: conversations took place without a human facilitator, and the
photograph being discussed could itself be edited. We consulted
experienced practitioners about how they guided conversations and how they
would approach changes to the photographs supporting them.
Because Memologue drew on RT to invite reflection, we interpret what
participants shared, how they redirected the conversation, and how they
responded to edits in light of that invitation. Clinical outcomes were
outside the scope of the study.

We held a 90-minute remote workshop with five RT practitioners (E1--E5), each
with at least ten years of professional experience and collectively spanning
dementia, aged, and palliative care. Appendix~\ref{app:workshop-practitioners} gives each practitioner's professional role
and years of experience. On Miro, they posted what they considered
important for effective reminiscence, mapped how they conducted conversations,
and divided these maps into stages annotated with questions and prompts. They
discussed adapting these practices to everyday use and reviewed brief
demonstrations of voice conversation and generative photo editing. We analysed
the workshop transcript and Miro artefacts using reflexive thematic analysis
\cite{braun2021onesize}. The workshop and subsequent field deployment were
conducted under a single protocol approved by the University of Technology Sydney
Human Research Ethics Committee (ETH25-11628).

\textbf{DR1. A flexible conversational scaffold.}
When mapping how they guided reminiscence, practitioners described asking one
question at a time and following up on what interested the person. They moved
between questions about what had happened and how it felt, and changed direction
when interest waned. E3 described the aim as an ``open natural dialogue, not a
quiz.'' We therefore designed Memologue to ask one open question at a time and
use the participant's latest contribution to guide the next. Participants could
pause, end the conversation, or resume it later with the same photograph.

\textbf{DR2. A photograph selected and explained by the participant.}
In describing how they opened a conversation, practitioners explained that
knowing the person helped them choose a cue that might bring a particular
experience to mind. As E4 put it, ``the most important thing is to really know
the patients well.'' In everyday use, participants could bring that personal
knowledge to the choice of photograph themselves. We designed each session to
begin with a photograph the participant selected and the question ``What
memories does this photo bring to mind?'' What participants chose to share
about the people, places, and feelings associated with the photograph then
informed the agent's follow-up questions.
Figure~\ref{fig:expert-workshop-scaffold} summarises these practices and how we
translated them into Memologue's conversational design.

\textbf{DR3. Purpose-contingent editing.}
We showed practitioners a photograph containing a backpack alongside an edited
version in which the backpack had been removed. They pointed out that the
backpack might be incidental to one person's story and central to another's.
Asked to consider the value of removing it, E1 explained that ``it depends on
the purpose of the reminiscence.'' We therefore designed the agent to offer
editing without suggesting what to change. Participants could continue talking
about the original photograph or say what, if anything, they wanted to change.
A detail mentioned in conversation became the subject of an edit only when the
participant asked for that change.

\textbf{DR4. Participant-authorised, traceable, and reversible editing.}
The same demonstration raised a further question about what would happen when
someone returned to the photograph. E2 wanted ``clarity that it was actually an
edited photo.'' Practitioners also wanted people to retain the original and be
able to reverse an unwanted change. We addressed these concerns before and
after generation. Before an edit was made, participants could inspect the
request the system had extracted from their words, revise it, and decide
whether to authorise it. Afterwards, Memologue kept the original and linked
each edited version to the request that produced it, so participants could see
what they had asked for and return to an earlier version.

\begin{figure*}[!tp]
  \centering
  \includegraphics[width=0.90\linewidth]{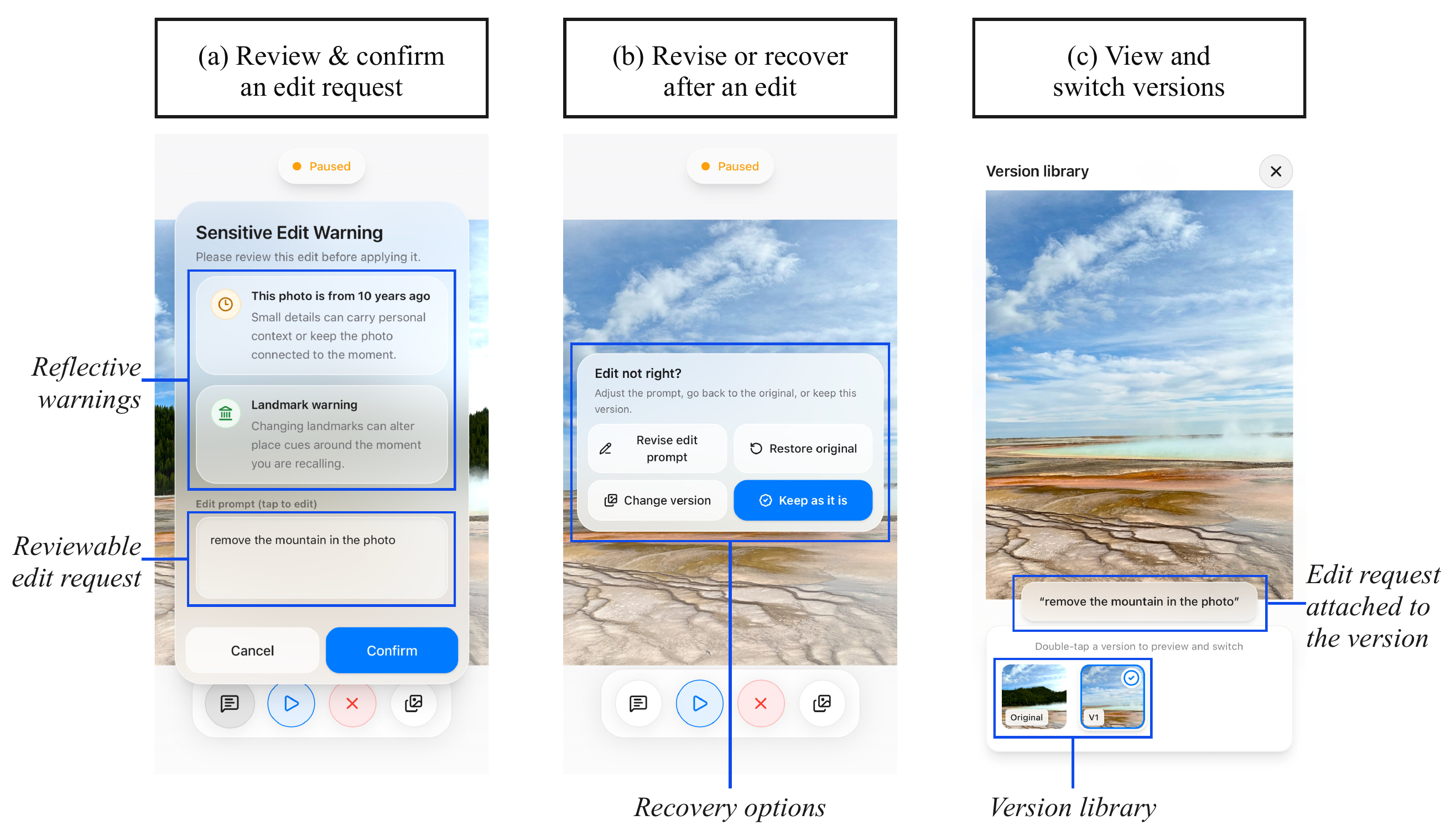}
  \caption{Editing before and after generation in Memologue. Before generation,
  participants can (a) review an extracted request and relevant warnings. After
  generation, they can (b) revise or move away from an unsatisfactory result
  and (c) inspect and switch between saved versions.}
  \Description{Three screenshots show an editable request with warning cards,
  post-edit options, and a version library that preserves the original and
  associates each edited version with its request.}
  \label{fig:editing-safeguards}
\end{figure*}

\begin{samepage}
DR1 and DR2 adapt established reminiscence practices for everyday use, while
DR3 and DR4 reflect practitioners' views on generative editing during the
demonstration. Sections~\ref{sec:conversation-design-control} and
\ref{sec:purpose-contingent-editing} describe how we implemented these
recommendations in Memologue's conversation and editing features, respectively.\par
\end{samepage}

\subsection{Conversation, Context, and Guarded Transitions (DR1 and DR2)}
\label{sec:conversation-design-control}

Following the practitioners' approach (Section~\ref{sec:design-rationale}),
we chose real-time, voice-only conversation so participants could talk with
the agent without looking away from the photograph to type.
If the agent misheard them, participants could clarify
what they meant in their next spoken turn. They could also open the transcript
from the control bar to check what the system had recognised.

From the home screen, participants start a conversation and upload a photograph
from their device. The agent asks, ``What memories does this photo bring to
mind?'' It uses a synthetic voice, with speaking and listening indicators
and no avatar or assigned persona. It asks one open question at a time,
drawing on the photograph, recent conversation, optional profile information,
and a text record of the people, places, events, and feelings participants
have mentioned. The interface controls when to invite editing or suggest
closing (Figure~\ref{fig:conversation-flow}). Resumed sessions use the saved
context. Appendices~\ref{app:model-configuration}--\ref{app:guarded-transitions}
give the model inputs, question repertoire, and transition rules.

\begin{figure*}[!tp]
  \centering
  \includegraphics[width=\linewidth]{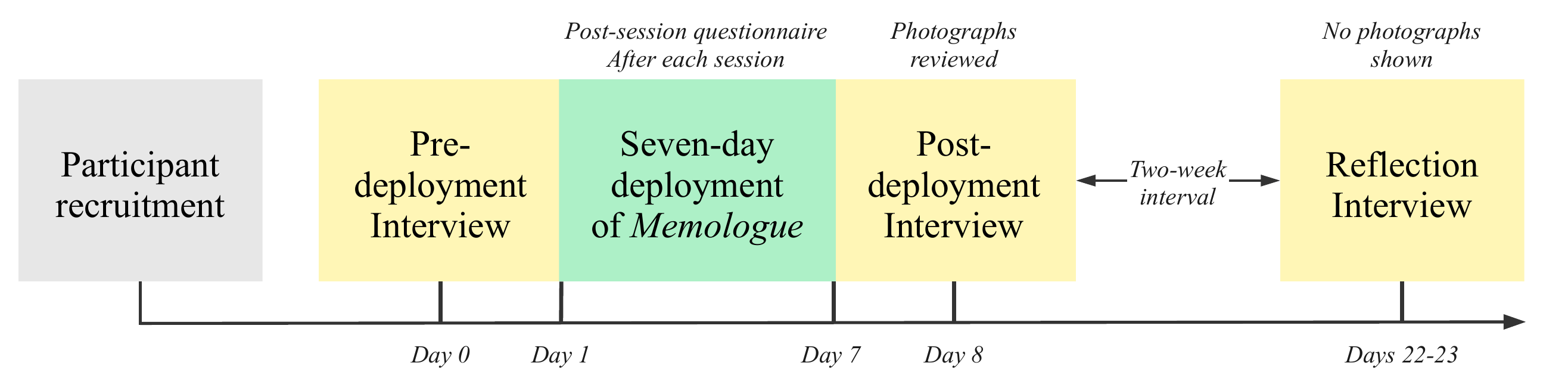}
  \caption{Study timeline: pre-deployment interview and onboarding (Day 0),
  seven-day deployment with post-session questionnaires (Days 1--7),
  post-deployment interview (Day 8), and reflection interview (Days 22--23).
  Photographs were reviewed during the post-deployment interview; none were
  shown during the reflection interview.}
  \Description{A horizontal study timeline begins with participant recruitment,
  followed by a pre-deployment interview and onboarding on Day 0. Participants
  used Memologue from Days 1 to 7 and completed a brief questionnaire after
  each session. A post-deployment interview with photographs reviewed took
  place on Day 8, followed by a two-week interval and a reflection interview
  on Days 22 to 23, during which no photographs were shown.}
  \label{fig:method-procedure}
\end{figure*}

\subsection{From Conversation to Participant-Authorised Editing (DR3 and DR4)}
\label{sec:purpose-contingent-editing}
\label{sec:editing}

In a new session, Memologue can offer one neutral editing invitation once
participants have established sufficient context. Participants can decline and continue with the
original photograph or request an edit at any point (DR3). A separate rule
governs invitations after resumption (Appendix~\ref{app:guarded-transitions}).

The extractor distinguishes a stated visual request from conversational uses
of words such as ``change'' or ``remove.'' When it extracts a request, Memologue
pauses the microphone and displays the instruction as editable text
(Figure~\ref{fig:editing-safeguards}a). Participants can correct or expand it
with the phone keyboard before confirming, or cancel it and restate the request
in the voice conversation. Informed by Wu et al.'s~\cite{wu2026happy} findings
on identity and contextual details, reflective warnings can appear for older
photographs or changes involving details such as faces, landmarks, or dates.
Only a confirmed request is sent with the active photograph to the image
model (DR4).

Memologue saves each generated version with its confirmed request and keeps
the original available. The agent is prompted to ask how it feels to see
the selected version and then return to the experience behind it. Participants can switch
versions at any time. If the system detects possible dissatisfaction, they
can revise the request, restore the original, select another version, or
keep the current result (Figure~\ref{fig:editing-safeguards}b--c).
Participants thus decide whether to edit, which change to authorise, and
which version to carry back into conversation (DR3 and DR4).

\section{Method}
\label{sec:method}

To address RQ1 and RQ2, we combined a seven-day field deployment of Memologue
with three semi-structured interviews for each of the 12 participants: a
pre-deployment interview, a post-deployment interview immediately after the
deployment, and a reflection interview approximately two weeks later. We
examined how participants engaged with Memologue while remembering with
personal photographs and how they made sense of their conversations and editing experiences over time.

\subsection{Participants}
\label{sec:method-participants}

We recruited participants through social media and word-of-mouth referrals. Eligible participants were
adults who had a personal photograph collection spanning at least five years,
had prior experience with conversational GenAI systems, and were willing to discuss photographs
from their own collections. Before deployment, two additional participants
completed a three-day pilot; their data were excluded from the analysis.
The field deployment involved 12 adults residing in Australia: six women and six men aged
21--40 years (mean age 27.9 years, standard deviation 5.5 years). This age range
reflects the recruited sample, not a predefined recruitment restriction. Participant
codes combine P, a study number, and a self-reported gender marker (F or M).
Participants reported their prior weekly GenAI use. Seven used it daily
(seven days), three frequently (three to six days), and two occasionally
(one or two days). Their occupations and GenAI use
frequency are summarised in Table~\ref{tab:field-participants}.

\begin{table}[!htbp]
  \centering
  \caption{Field deployment participants and their self-reported frequency of GenAI use
  before deployment. Participants are grouped by gender and ordered by age
  within each group.}
  \label{tab:field-participants}
\Description{Participant characteristics for 12 adults, with columns for participant code,
age, gender, occupation, and prior use of generative AI. Rows are grouped by
gender and ordered by age within each group. Six women and six men
participated, ranging in age from 21 to 40. Seven used generative AI daily,
three frequently, and two occasionally.}
  \small
  \setlength{\tabcolsep}{2.2pt}
  \renewcommand{\arraystretch}{1.10}
  \begin{tabular}{@{}cll>{\raggedright\arraybackslash}p{0.436\linewidth}>{\raggedright\arraybackslash}p{0.204\linewidth}@{}}
    \toprule
    \textbf{Code} & \textbf{Age} & \textbf{Gender} &
    \textbf{Occupation} & \textbf{Prior GenAI use} \\
    \midrule
    P1F & 21 & Female & Illustrator & Daily \\
    P2F & 22 & Female & Student & Frequently \\
    P3F & 25 & Female & Bank relationship manager & Occasionally \\
    P4F & 26 & Female & User experience designer & Daily \\
    P5F & 27 & Female & Clothing-store manager & Daily \\
    P6F & 31 & Female & User experience designer & Daily \\
    P7M & 24 & Male & Student & Daily \\
    P8M & 25 & Male & Photographer & Frequently \\
    P9M & 29 & Male & Music producer & Frequently \\
    P10M & 30 & Male & Graphic designer & Daily \\
    P11M & 35 & Male & Accountant & Daily \\
    P12M & 40 & Male & Public servant & Occasionally \\
    \bottomrule
\end{tabular}
\end{table}

\subsection{Procedure}
\label{sec:method-procedure}

Figure~\ref{fig:method-procedure} summarises the study timeline. We conducted
all interviews remotely via Zoom, recorded the audio with consent, and
transcribed them. Appendices~\ref{app:onboarding-questions}
and~\ref{app:post-session-questionnaire} give the onboarding and post-session
questions.

\textit{Consent and data handling.} Before consent, participants received
information about the data collected and retained, including Zoom interview
recordings and the materials in Table~\ref{tab:method-data-sources}. Research
materials were stored with access controls, de-identified before analysis, and
used only for research. Photographs of other adults were permitted;
participants were asked to avoid private or sensitive material. Participants
were informed that photographs, text, and microphone audio were processed
through paid Gemini API services. Under the paid-service terms governing
deployment, submitted content and responses were not used to improve Google
products, although temporary retention for abuse monitoring was possible.%
\footnote{\url{https://ai.google.dev/gemini-api/terms}}
Memologue did not retain raw in-app microphone audio. Participants could
withdraw and request deletion before their records were de-identified and
incorporated into the analysis.

\textit{Pre-deployment interview and onboarding.} On Day 0, participants
provided consent and completed a 10-minute semi-structured interview about how
they revisited and edited personal photographs, their prior use of GenAI
photo-editing and voice tools, and their expectations of GenAI-supported
remembering. Participants then completed onboarding using a stock photograph.
We told participants that editing was optional and that they could decline an
invitation and continue the conversation without changing the photograph. We
then demonstrated how to converse with the conversational agent, request an edit,
and switch between versions. We did not explain the reflective warnings or
recovery options that could appear during editing, allowing participants to
receive them while using their own photographs. Participants were encouraged
to explore photographs with varied subjects and from different periods of
their lives.

\textit{Deployment and post-session questionnaires.} During Days 1--7,
participants used Memologue in their own time and context. They were asked to complete at least
three sessions, while choosing the photographs, timing, and duration
themselves. Three open-ended in-app questions took one to two minutes after each
session. They asked how participants experienced the agent, what prompted
them to pause or notice something new, and how the edit felt or why they
kept the photograph unchanged. We sent a brief reminder after
three consecutive days without a session.

\textit{Post-deployment interview.} On Day 8, participants completed a 50--60-minute
semi-structured interview. They first described their overall experience,
including their views of the conversations, photo editing, and the
conversational agent's role. The researcher and participant then reviewed every
session in chronological order, examining conversation logs and original and edited
photographs in the version library. They discussed any reflective warnings, recovery
options, or version-library controls they had seen during use, how these
features were understood, and what participants wanted such a system to do or
avoid. Participants could continue using Memologue during the two-week interval
before the reflection interview. During that interview, we asked whether
and how they had used the application again during this period.

\textit{Reflection interview.} About two weeks after the Day~8 review, we began a
15-minute interview by asking what first came to mind about using Memologue. The researcher
showed no images and did not name particular photographs, edits, or conversations. For the
sessions participants raised, we asked what they recalled, including any
questions or warnings, which version they would keep (original, edited, or
both), and why. We asked about changes in the photograph's meaning, the
agent's role, and whether they had revisited, thought about, or discussed
the photographs outside the study. We closed by asking what a personal
photo library should offer or avoid and inviting further comments. The
interview explored participants' reflections without testing recall accuracy.

\subsection{Data Collection and Analysis}
\label{sec:method-analysis}

We linked records across sources by participant and photo session identifiers to examine activity, immediate responses, and later
interpretations together \cite{flick2022triangulation}. Session identifiers
combine participant codes with chronological session numbers: P7M-S4 denotes
P7M's fourth photo session. Table~\ref{tab:method-data-sources} lists these
records.

\begin{table}[!htbp]
  \caption{Data sources included in the field deployment \mbox{analysis}.}
  \label{tab:method-data-sources}
\Description{Five data sources are paired with the records analysed. Session records cover
new sessions, days of use with a new session, and resumptions. Conversation
logs record participant and agent turns. Editing records include requests,
original and edited photographs, warnings, revisions, recovery actions, and
version switches. The remaining sources are written responses to three
open-ended questions after each session and transcripts of the
pre-deployment, post-deployment, and reflection interviews.}
  \centering
  \small
  \setlength{\tabcolsep}{4pt}
  \renewcommand{\arraystretch}{1.12}
  \begin{tabular}{@{}
>{\raggedright\arraybackslash}p{0.310\linewidth}
>{\raggedright\arraybackslash}p{0.65\linewidth}@{}}
    \toprule
    \textbf{Data source} & \textbf{Records included} \\
    \midrule
    Session records &
    New photo session starts, new-session days, and resumptions of existing
    photo sessions. \\

    Conversation logs &
    Turns from participants and the conversational agent in each photo session. \\

    Editing and version records &
    Edit requests, original photographs and edited versions, reflective warnings, request
    revisions, recovery actions, and version switches. \\

    Post-session questionnaire responses &
    Written responses to three open-ended questions after each photo session. \\

    Interview transcripts &
    Transcripts from the pre-deployment, post-deployment, and reflection interviews. \\
    \bottomrule
  \end{tabular}
\end{table}

Onboarding demonstration records were excluded from analysis. Three
conversations during the subsequent two-week interval, one each from P2F,
P11M, and P12M, were excluded from interaction totals and conversation-log
analysis to maintain the shared deployment window.

\textit{RQ1.} Scripts summarised interaction records for 58 photo sessions during the seven-day deployment
(Appendix~\ref{app:counting-rules}). We classified an editing session as
unfulfilled if none of its generated versions realised the intended change in
the participant's view. A rejected version was one the participant reported
deciding not to keep.

The first author classified goal origin for each of the 57 sessions with edit requests.
A session counted as drawing on conversation if at least one editing goal
drew on preceding discussion. We assessed goal origin separately from when
the agent invited editing. The first author
also coded editing purposes from conversations, edit requests, questionnaires,
and interviews, starting with the eight intentions Wu et al.~\cite{wu2026happy}
identified in guided editing tasks. We added purposes inductively when the existing categories did
not fit, then grouped related purposes. A session could involve several
purposes. The second author reviewed these classifications and all authors
discussed them. Where a version realised the intended change, we classified
what participants did after editing. We also reviewed participants' questions
in context, distinguishing those that managed the interaction from those
seeking information, explanations, or evaluations (Appendix~\ref{app:counting-rules}).
We open-coded whole conversations and developed themes through reflexive
thematic analysis~\cite{braun2021onesize}, reading editing records,
questionnaire responses, and post-deployment interviews alongside the logs.

\textit{RQ2.} Our reflexive thematic analysis of interview transcripts also
drew on questionnaires and selected interaction records. The first author
ordered materials chronologically. The first and second authors independently
coded all interview transcripts and compared interpretations. The third and
fourth authors reviewed themes, extracts, and contrasting cases to refine theme
boundaries. Our HCI backgrounds in memory technologies, conversational
interaction, and human--GenAI interaction informed these interpretations.

For the deployment sessions participants raised and discussed in detail at
reflection interviews, we summarised version preference, the version first
recalled, source attribution, and later associations. Participants'
descriptions informed our coding of associations as welcome, unwelcome, or
mixed. We reported counts across these cases and recorded interval-use cases
separately (Appendix~\ref{app:reflection-outcomes}).

\begin{figure*}[!tp]
  \centering
  \includegraphics[width=0.94\linewidth]{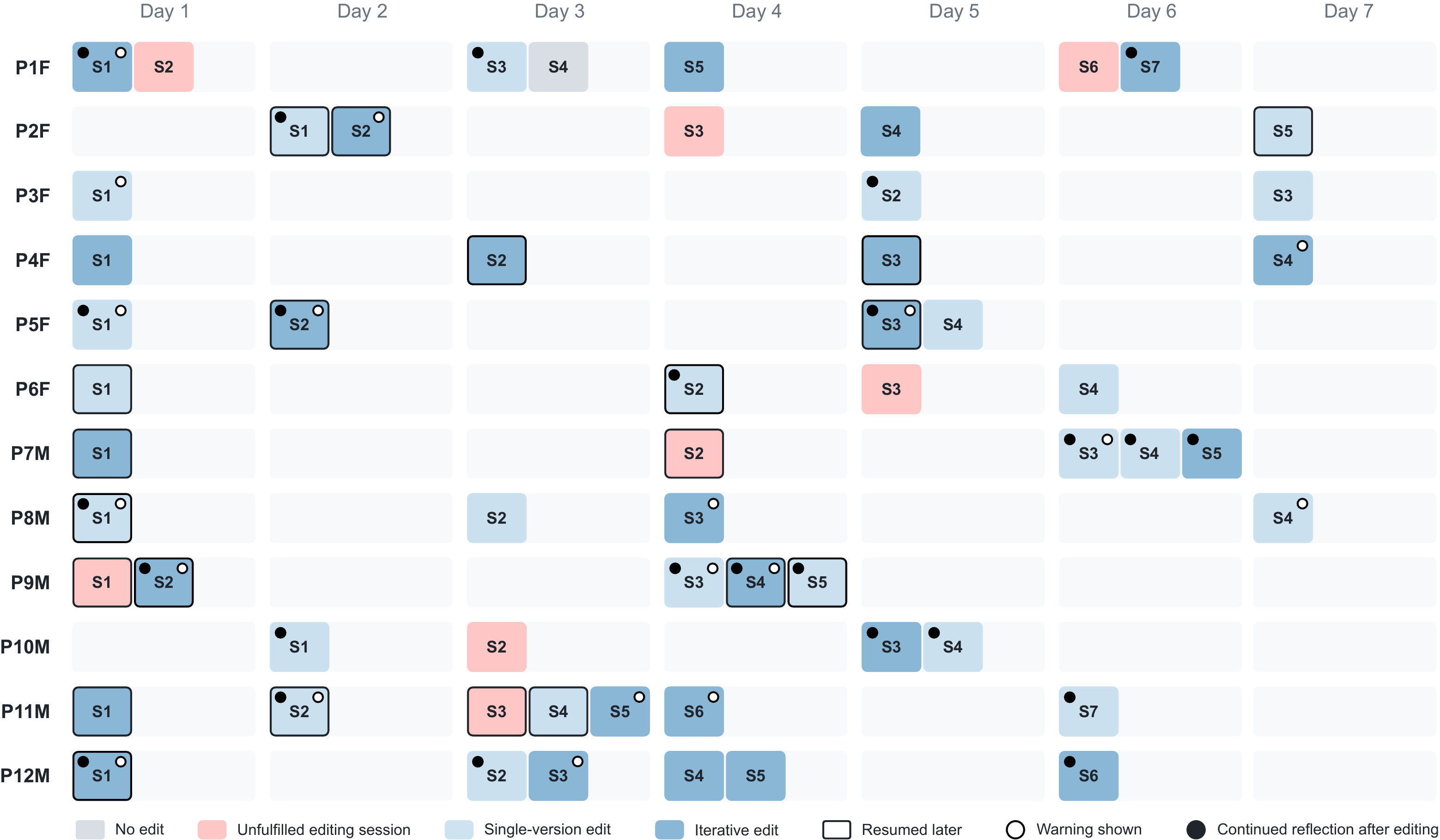}
  \caption{Participant interaction across the seven-day deployment. Each tile
  represents one photo session and is positioned on the day it began. Grey
  indicates no edit; pink indicates an unfulfilled editing session, in which no
  edited version fulfilled the participant's intended change; light blue
  indicates a single-version edit; and dark blue indicates iterative editing or
  version navigation. Outlines mark sessions resumed later; open circles mark reflective
  warnings; and filled circles mark continued reflection after editing.
  A session can carry more than one marker. Sessions are positioned by their
  start date; outlines indicate later returns without showing when those
  returns occurred.}
  \Description{A seven-column grid shows 58 photo sessions for 12 participants,
  P1F through P12M, positioned by the day on which each session began. Grey,
  pink, light-blue, and dark-blue tiles represent no edit, an unfulfilled
  editing session, a single-version edit, and iterative editing or version navigation. Outlines mark
  sessions resumed later, open circles mark reflective warnings, and filled
  circles mark continued reflection after editing.}
  \label{fig:participant-interaction-overview}
\end{figure*}

\section{Findings}
\label{sec:findings}

We first present a descriptive overview of system use
(Section~\ref{sec:interaction-overview}), then report themes on how
participants shaped conversations, connected conversation with editing, responded to safeguards, and later experienced their photographs
\mbox{(Sections~\ref{sec:conversation-in-practice}--\ref{sec:encounters-later-remembering})}.

\subsection{Interaction Overview}
\label{sec:interaction-overview}

Participants used Memologue across 58 photo sessions
(Figure~\ref{fig:participant-interaction-overview}). The 12 participants began
new sessions across 43 new-session days (median 4 days per participant, range
2--5) and completed a median of 4.5 sessions each (range 3--7). Across these
sessions, participants and the conversational agent exchanged 1,779
conversational turns. Nine participants returned to 21 existing photo sessions,
producing 29 resumptions and continuing some interactions beyond the day on
which they began.

Participants made at least one edit request in 57 of the 58 photo sessions.
In the remaining session (P1F-S4), the participant declined the invitation
and continued the conversation. Among the 57 sessions with edit requests,
participants first raised editing after an agent invitation in 42 sessions
and without a prior invitation in 15.
All 57 sessions containing edit requests produced at least one edited version.
In eight, none of the generated versions fulfilled the intended change in the
participant's view; 24 followed a single-version pathway, and 25 involved
iterative editing or version navigation. Reflective warnings appeared in 19 sessions involving 10
participants.

In the 49 sessions with at least one version that participants regarded as
realising the intended change, subsequent activity took different forms.
In 25, involving 11 participants, participants responded to the edited photograph and
continued discussing past experiences, feelings, or what the photograph meant
to them. In 13 sessions, they continued editing or comparing and selecting
versions; in 11, they commented on the result and ended the session, or ended
soon after generation.

\subsection{Conversations Expanded Through Participant Initiative}
\label{sec:conversation-in-practice}

The conversational scaffold provided an initial structure, yet
participants shaped conversations, extending recollections
beyond the photograph and redirecting the agent.

\subsubsection{Participants' Recollections Extended Beyond the Photograph}
\label{sec:conversation-beyond-photograph}

The conversational agent used four categories of context questions: what was
happening, when it occurred, who was involved or where it took place, and how the
experience felt. Across the 58 photo sessions, all four categories were
established in 56. Of these 56 sessions, the conversational agent explicitly
asked about all four categories in 28. In the remaining 28, participants
supplied at least one category before it was requested, allowing subsequent
questions to build on what they had already introduced.

In P7M-S4, an empty university road first brought ``a sense of calm,''
yet after P7M removed roadside bicycles and the agent asked what else
came back, he connected that calm to a failed experiment, pre-meeting
frustration, and walking through the empty campus. He later noted that
these follow-up questions helped him articulate a private reflection he
would not usually share with friends.

P5F-S4 began with a casual selfie taken at a work desk, which P5F
initially saw as unflattering and without much meaning. After she asked
the conversational agent what it thought of the photograph, the
conversation moved from her present appearance to how she had changed
over five years. P5F recognised the desk as a goal she had once imagined
and realised that she had overlooked ``those small achievements that
I've made by myself.'' Further reflection connected the selfie to
maturity and a more positive view of ageing. In the post-deployment
interview, P5F said that the conversation gave her ``a different
emotional connection to the photograph'' and made her look more
carefully at the person she saw in it.

For every participant, manual review identified at least one sequence
in which they responded to a question about a detail they had introduced
by connecting the photograph with further events, relationships, feelings,
or interpretations beyond the frame.

\subsubsection{Participants Redirected and Reoriented the Conversation}
\label{sec:conversation-jointly-shaped}

Participants did not only answer the conversational agent's questions. Across
18 sessions, nine participants asked 27 questions that managed how the conversation
proceeded. They requested clarification, corrected assumptions, redirected
topics, or challenged further prompting when they had nothing more to add.

P11M-S4 shows how such a repair could open a new direction. When the
conversational agent moved from discussing his birthday photograph to an
editing invitation, P11M instead asked for the agent's view:

\begin{quote}
\small
\textbf{Conversational agent:} ``Would you like to change anything in the
photograph?''

\textbf{P11M:} ``Yes. What do you think of the photograph?''

\textbf{Conversational agent:} ``Sure. What do you think of it?''

\textbf{P11M:} ``I'm asking you.''
\end{quote}

The conversational agent then mentioned P11M's smile, the pink toy he was
holding, and the birthday balloons behind him. P11M said that the balloons had
left little impression at the time, but that the photograph now brought them
back. By insisting that the agent answer, P11M changed both who contributed next
and what the photograph brought into the conversation.

Across 10 sessions, six participants asked 14 questions seeking factual
information, explanations, or the conversational agent's reading of a
photograph. These
questions temporarily positioned it as an observer or informant rather than
only a questioner. In P12M-S6, for example, the participant described a highway
running over the sea but could not recall its name. The conversational agent
suggested the Sea Cliff Bridge, which P12M confirmed before adding that the
group had stopped at a lookout and walked towards it. In both cases, the
agent's contribution became material that participants included in their own
descriptions of the photographs.

Other questions targeted the conversational agent itself. In P9M-S5,
when the conversational agent brought up fashion, P9M asked how it knew
of that interest. He had listed it at onboarding but had not mentioned
it during the session. The agent suggested it had inferred the interest
from an earlier remark about music.

Repeated use also made unwanted directions visible. P5F described recurring openings as ``very formulaic'' and said that
anticipating the next question reduced her desire to share. Conversational direction was therefore shaped
not only by generated questions, but by participants deciding what needed
clarification, what the conversational agent should contribute, and when a
thread had run its course.

\begin{figure*}[!tp]
  \centering
  \includegraphics[width=0.89\linewidth]{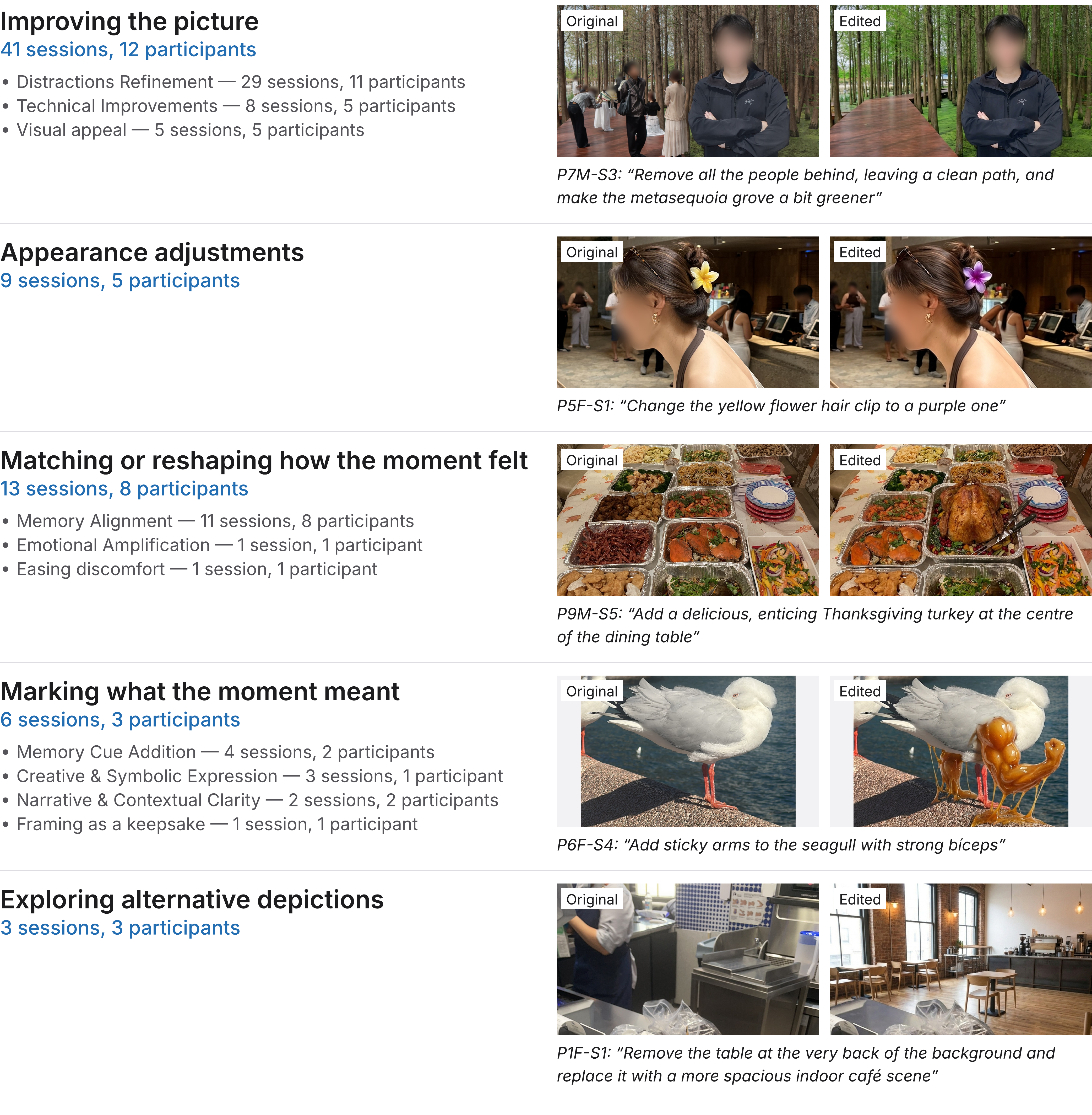}
  \caption{Five groups of editing purposes across 57 sessions with edit requests.
  Each row gives session and participant counts alongside cropped views of the
  original photograph and an edited version from one session. Each photo pair is labelled
  with the participant ID, session number, and confirmed edit request. A session can appear in
  more than one group.}
  \Description{Five rows list editing purposes on the left and pair an original
  photograph with an edited version on the right. Each pair is labelled with
  the participant and session IDs and the requested edit. Counts
  give sessions and participants, in that order. Improving the picture (41, 12)
  includes distraction removal (29, 11), technical improvements (8, 5), and
  visual appeal (5, 5). In P7M-S3, the images show people removed from a woodland path
  and the trees made greener. Appearance adjustments (9, 5) shows a yellow
  flower hair clip changed to purple in P5F-S1. Matching or reshaping how the moment felt
  (13, 8) includes memory alignment (11, 8), emotional amplification (1, 1),
  and easing discomfort (1, 1). In P9M-S5, the edited photograph shows a turkey added
  to the centre of a Thanksgiving table. Marking what the moment meant (6, 3)
  includes adding memory cues (4, 2), creative and symbolic expression (3, 1),
  narrative and contextual clarity (2, 2), and framing a photograph as a
  keepsake (1, 1). In P6F-S4, the participant requested ``sticky arms'' with strong biceps,
  meaning simple hand-drawn arms, to represent the seagull's strength. The edited
  photograph shows the bird with large, flexed arms. Exploring alternative depictions (3, 3)
  shows the P1F-S1 caf\'e scene reimagined as a more spacious interior.
  A session can appear in more than one group.}
  \label{fig:editing-purposes}
\end{figure*}

\begin{figure*}[!tp]
  \centering
  \includegraphics[width=0.97\linewidth]{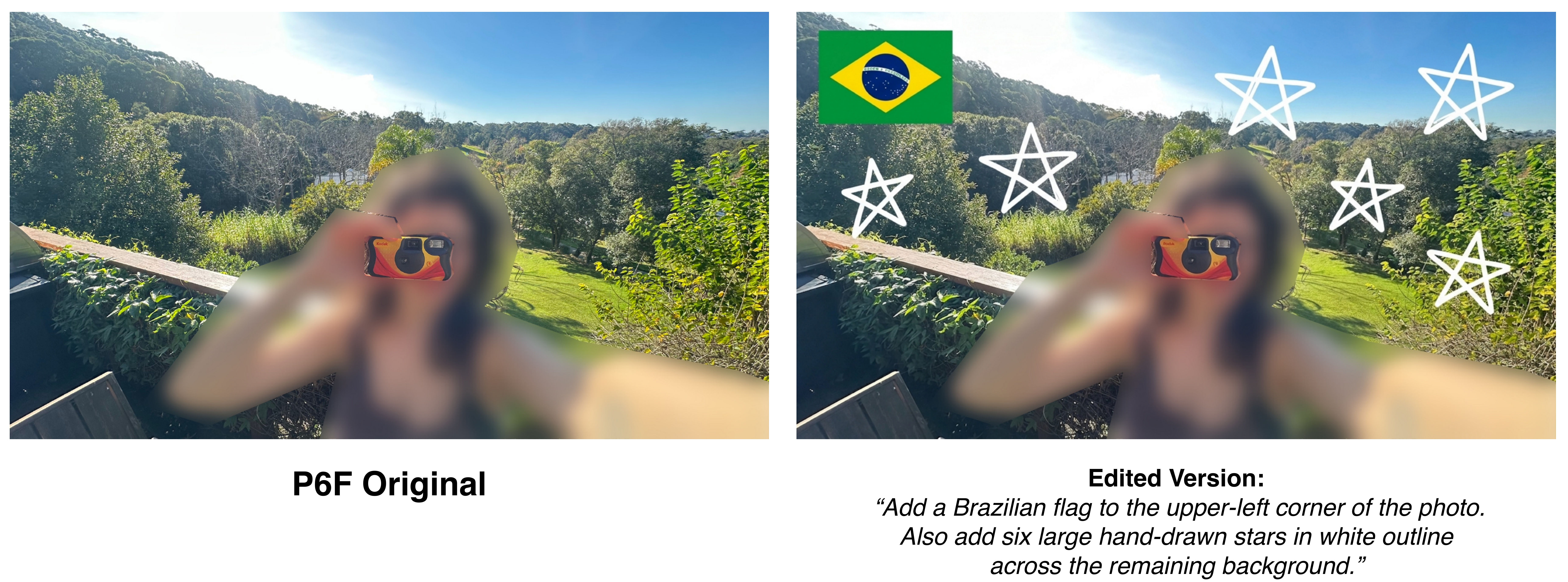}
  \caption{From conversation to visual change in P6F-S2. After discussing
  family and World Cup memories, P6F authorised the addition of a Brazilian
  flag and six outlined stars. Viewing the edited photograph prompted further
  reflection on P6F's connection to Brazil and the World Cup.}
  \Description{Two versions of P6F-S2's photograph shown side by side. The
  edited version adds a Brazilian flag in the upper-left corner and six large
  white outlined stars across the background.}
  \label{fig:conversation-to-visual-change}
\end{figure*}

\subsection{Selective Connections Between Conversation and Editing}
\label{sec:negotiable-editing}

Across the 58 sessions, only P1F-S4 involved no edit request: P1F left
a food photograph unchanged because it already carried what mattered,
then continued reflecting on childhood memories at her grandparents'
home. Because regular invitations made editing a recurring opportunity
(Section~\ref{sec:interaction-overview}), our analysis focuses on what
participants chose to change and how their requests related to the
preceding conversation.

Across the 57 sessions with edit requests, we identified 12 specific
editing purposes, comprising Wu et al.'s~\cite{wu2026happy} eight
intentions and four additional purposes: visual appeal, easing
discomfort, framing as a keepsake, and exploring alternative depictions
(such as reimagining a scene as a different setting). We organised
these specific purposes into five broader groups
(Figure~\ref{fig:editing-purposes}), with a session able to span
multiple specific purposes or groups. Improving the picture was the
most common group, occurring in 41 of the 57 sessions and across all
12 participants. Yet the same visual operation could serve different
purposes. P8M removed people from a plaza photograph (P8M-S4) to draw
attention to the symmetry of the architecture, whereas P1F removed a
bird that had first caught her attention (P1F-S3) because seeing it
standing in the rain made her uncomfortable. With the bird gone, P1F
said, the photograph ``became calm again.''

Participants chose photographs from their own libraries, and we had
encouraged them to include varied subjects and periods. Some sampled
widely by type or at random (P8M, P3F, P9M), while others picked recent
events they wanted to talk about (P4F). We identified six sessions that opened with an editing or practical task.
In some of these sessions, the task guided the choice of photograph, as when P3F chose an old meeting photograph to update the date
on the screen for a work report (P3F-S1). In 42 of the 57 sessions with
edit requests, participants first raised editing after the agent invited it.
P2F, for example, asked to brighten a photograph of a meal with her parents
because it looked too dark (P2F-S1).

We found no clear change in purposes over the week. Three of the six sessions that
opened with an editing or practical task were participants' first sessions, and later sessions
concerned how the moment felt or what it meant slightly more often (16 of 45, against
3 of 12 first sessions). With three to seven sessions per participant, these shifts
were small next to differences between participants: P8M removed distractions in all
four of his sessions, whereas P6F marked what a moment meant to her in all four of
hers.

We also examined whether each session included an edit request that drew on
the preceding conversation.
In 25 sessions involving nine participants, at least one edit request used
something discussed in the preceding conversation. In 23 sessions, nine participants moved
to a change that was not drawn from that conversation, such as removing a
visible distraction or adjusting the photograph's lighting. In the remaining
nine sessions, seven participants already had a particular edit in mind or returned to continue an
earlier attempt. In 12 of the 19 sessions in the two groups concerned with matching or reshaping
how the moment felt or marking what it meant, at least one edit request drew on
the preceding conversation. This also occurred in 11 of the 35 sessions concerned
solely with improving the picture or adjusting someone's appearance. The
remaining three sessions included requests to explore alternative depictions. The following sections
examine how conversational material sometimes became a visual change that
prompted further reflection, and how participants experienced the safeguards
around editing.

\subsubsection{When Editing Extended the Conversation}
\label{sec:materialising-conversational-possibilities}

Thirteen sessions involving seven participants formed a sequence in which
material from conversation informed an edit request, an edited version was
generated, and participants continued reflecting on the photograph through
their responses to that version.

In P6F-S2 (Figure~\ref{fig:conversation-to-visual-change}), a photograph from
a birthday trip with her partner prompted recollections of childhood holidays
in Brazil. Discussing the disposable camera used on the trip, P6F connected
watching football with her partner to watching World Cup matches with family:

\begin{quote}
\small
\textbf{Conversational agent:} ``How did it feel to share that moment with
[your partner], knowing it connected to those childhood World Cup memories?''

\textbf{P6F:} ``It was lovely. We wore our Brazil jerseys. I was thinking
that I could add a Brazilian flag to this photo.''
\end{quote}

P6F proposed the flag before the agent invited an edit. After reviewing and
expanding the request, she authorised a flag and six outlined stars. On seeing
the result, she said, ``I loved it. It demonstrates part of what that day
meant for me.''

In P9M-S3, a still from a rehearsal video prompted recollections of the
first performance he and his friends had organised, which he described as
``a small step on our path towards our dreams.'' When invited to edit,
he proposed adding black marker lettering reading ``[group name]'s first
performance'' to a small whiteboard behind them. When the agent said it could not make the change, P9M clarified that it should look as though it had
been there at the time and confirmed the edit. He said the added text
clarified the occasion, and follow-up questions led him to discuss
their first song and teamwork.

In these sequences, the proposed changes drew on what participants had
already discussed. The generated versions then provided a new focus for
talking about the photographs and the experiences associated with them.

\begin{figure*}[!tp]
\centering
\includegraphics[width=\linewidth]{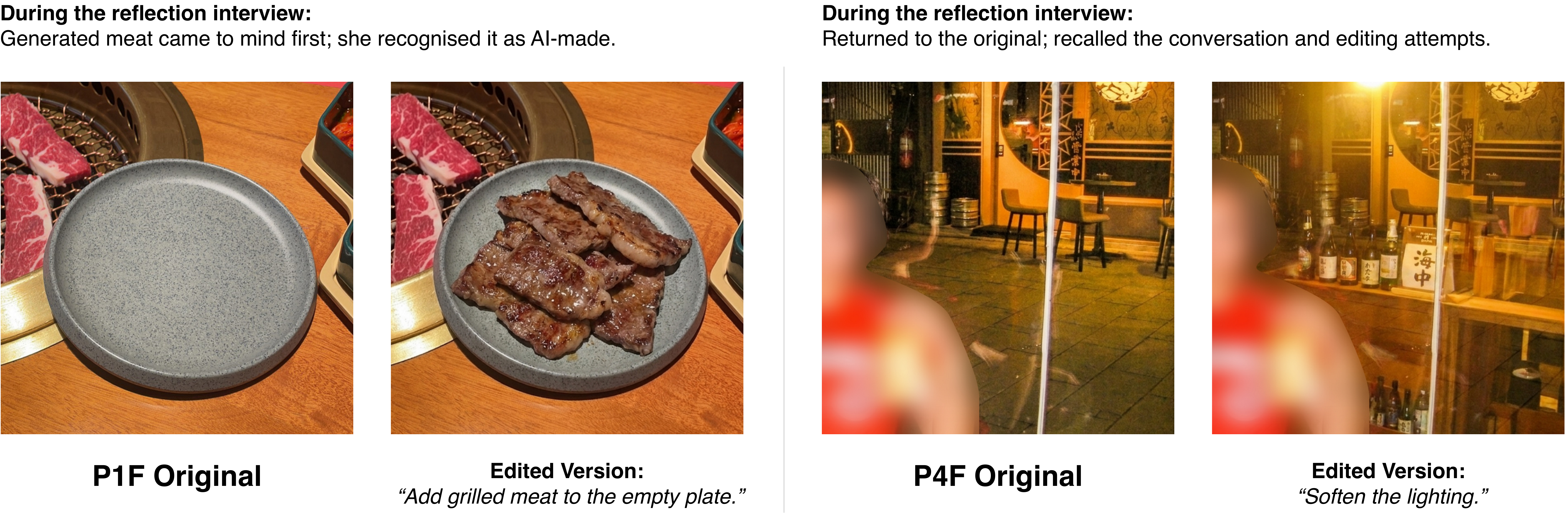}
\caption{Two trajectories reported during the reflection interview.
For P1F, generated meat came to mind first while she identified it as
Memologue's addition; for P4F, the restored original brought back the
earlier conversation and editing attempts. Italicised text indicates the
requested edits. Photographs are cropped consistently within each pair
to show the changed regions.}
\Description{Four panels compare original and edited photographs for P1F
and P4F. The P1F pair shows a cropped view of an empty plate and an edited
version containing grilled meat. The P4F pair shows cropped original and
edited photographs, with the edited version containing softened lighting
and generated Japanese-bar details. Text above each pair summarises what
came to mind during the reflection interview, and the participant shown
in the P4F photographs is de-identified.}
\label{fig:later-photo-associations}
\end{figure*}

\subsubsection{Reviewing Changes Without Losing the Flow}
\label{sec:keeping-visual-actions-negotiable}

Participants could correct the agent aloud, review requests, and switch
versions (Section~\ref{sec:purpose-contingent-editing}). Those who saw
reflective warnings first encountered them when using their own photographs
(Section~\ref{sec:method-procedure}).

During conversation, participants could correct the agent aloud. In P9M-S4,
the agent asked what P9M liked about the colour of a concrete building. He
replied, ``I didn't say the colour was nice, you misheard \ldots{} I meant
its overall form.'' The agent apologised and asked what he found striking
about the building's shape.

For edits, participants could revise the instruction itself before it was
carried out. Across 76 request reviews, nine participants revised the wording
in the on-screen text field on 18 occasions.

One of these revisions concerned P9M's photograph of a Thanksgiving meal
(P9M-S5).

\begin{quote}
\small
\textbf{Conversational agent:} ``Would you like to change anything in
this photo?''

\textbf{P9M:} ``The turkey was still in the oven. I took this photo
before it was served, so I'd like that big, fragrant turkey to appear
in the photo too.''
\end{quote}

The agent then asked whether the turkey looked as P9M remembered it,
although no edited image had appeared. When P9M asked it to go ahead,
the review field opened with just ``add it.'' He typed ``add a delicious,
enticing Thanksgiving turkey at the centre of the dining table'' and
confirmed the request. The edited photograph shows the turkey at the
centre of the table (Figure~\ref{fig:editing-purposes}, third row).
Asked what he thought of the result, P9M called it ``very realistic.''
A few turns later, the conversational agent asked about the rest of
the meal:

\begin{quote}
\small
\textbf{Conversational agent:} ``Apart from the turkey, is there
anything else you'd like to keep in this photo?''

\textbf{P9M:} ``You can see some specialities from Wenzhou in the
photo. Being able to eat food from home on the other side of the
world was quite moving.''
\end{quote}

At the reflection interview about two weeks later, with no photographs
shown, P9M said the edited version came to mind first, although he
preferred to keep the original (Table~\ref{tab:reflection-outcomes}).

Reflective warnings accompanied 28 reviews across 19 sessions involving
10 participants. Participants proceeded with 25 of these requests. The remaining
three were cancelled in P12M-S1 while P12M was editing the same seven-year-old
reunion photograph. Two carried only the age warning; the third carried both
age- and body-related warnings. Seven participants also switched between saved
versions on 14 occasions. Warnings created pauses in an editing process that
usually continued, while request revisions and version switches let participants
adjust proposed changes and reconsider results.

P5F described a warning as a ``reminder'' that provided ``a moment to think,''
while P2F called it information that made her reconsider whether a proposed change
was appropriate. These comments position warnings as support for making a decision
rather than instructions about what that decision should be.

These protections could also introduce friction. P8M said that request review
``helped me confirm what I wanted to change,'' but was still ``a small
interruption.'' P4F valued a version library that was easy to find without
continually occupying the interface. P1F similarly wanted versions saved ``in
the background,'' so that ``when I need them, they should be there.'' Participants
wanted clear information about proposed changes and easy access to alternative
versions without unnecessary interruptions to the conversation.

\subsection{What Photographs Later Brought Back}
\label{sec:encounters-later-remembering}

Conversation and editing became part of what participants later
associated with their photographs. About two weeks after reviewing the
photographs and versions with us, the reflection interview covered only
sessions participants recalled without viewing any images. Table~\ref{tab:reflection-outcomes}
(Appendix~\ref{app:reflection-outcomes}) summarises the 19 deployment
cases raised and discussed in detail across all 12 participants,
alongside one separately identified case from interval use.

Across these 19 cases, participants preferred the original in ten and an
edited version in nine. In seven of the ten cases where the original was
preferred, an edited version nevertheless came to mind first. The reverse
also occurred: P8M preferred the edited school-gate photograph with
background people removed, but recalled the original first (P8M-S3).
Different versions could also carry different associations. For P12M-S2,
the original television photograph brought back watching a basketball
game, while the framed version made the moment feel worth keeping and
displaying. He preferred the edited version, had opened the photograph
again between interviews, and described Memologue as having helped
``turn a photo into a memento.''

Participants described generated details as memorable while identifying
them as AI additions. In P1F-S7, Memologue added grilled meat to an empty
plate in a barbecue photograph. P1F preferred the edited version, recalled
it first, and valued the association it brought. She described the added
meat as a ``memory anchor'' and explained: ``Now my memory of this
photograph is entirely focused on the area it edited; I barely remember
even the parts it did not change. I only remember the part it edited.''
She identified the meat as Memologue's addition and recalled asking the
agent what it had based the change on. P6F likewise recognised the arms
added to her seagull photograph as generated (P6F-S4). Although she had
requested hand-drawn arms with biceps, she disliked their appearance and found them
difficult to forget. Alongside this image, she remembered the valued
feelings explored in conversation.

Later associations varied among the ten cases in which the original was
preferred: five were interpreted as welcome, three as mixed, and two as
unwelcome. One of the lighting edits to P4F's bus-stop photograph introduced
an implausible Japanese bar (P4F-S2). She reported returning to the original
and keeping none of the edited versions, yet named an edited version as
the first that came to mind. Seeing the original again through her camera
roll and Instagram brought back the editing attempts and conversation,
creating a ``funny, interesting, and more personalised'' association.
As she put it, ``The edit was not successful, but I quite enjoyed trying.''
Figure~\ref{fig:later-photo-associations} illustrates P1F's remembered
generated detail and P4F's association with the editing process.

In contrast, P11M-S5 left an unwelcome association. Earlier in the
conversation, P11M had recalled having coffee on a rooftop in Barcelona.
When he requested an edit to remove his glasses, Memologue displayed a
warning about facial edits before he confirmed the change. He disliked
the generated portrait and restored the original. Both versions remained
in the library, and the conversational agent asked what he now noticed
in the photograph. In the reflection interview two weeks later, he
preferred the original and still recalled the discomfort of seeing an
edited face that no longer looked like his own. These reflections connected photographs with
valued attempts and lingering discomfort, even when the original remained
preferred.

\section{Discussion}
\label{sec:discussion}

Our findings show how conversation and generative editing became part of
participants' ongoing engagement with personal photographs. Participants
discussed what photographs brought to mind; in some sessions, this material
informed proposed changes they reviewed and sometimes revised before
authorising. Generated versions could provide a further focus for
conversation. Later recollections also included experiences of talking
about and editing a photograph, even when participants preferred the
original. These associations could be valued or unwelcome. We therefore
consider editing as one part of remembering with photographs, alongside
conversation and later reflection. We discuss how these activities became
connected, why restoring an image does not undo the experience of editing
it, and what this means for designing and evaluating conversational GenAI photo
editing for everyday remembering.

\subsection{Conversation and Editing as Ways of Re-engaging with Photographs}
\label{sec:discussion-continuing-history}
\label{sec:discussion-photouse}
\label{sec:discussion-talk-to-action}

Discussing people, feelings, and events beyond the frame helped participants
articulate what a photograph brought back, what mattered to them, and sometimes
what they wanted to change (Section~\ref{sec:conversation-in-practice}).
The connection with editing was selective: at least one request drew on preceding
conversation in 25 of the 57 sessions containing edit requests; others involved
a separate editing goal or an existing attempt
(Section~\ref{sec:negotiable-editing}). We interpret this variation as participants
using conversation and editing for purposes that could overlap without coinciding:
personally meaningful discussion could coexist with editing directed at another
concern.

Clark and Brennan's purpose-specific view of grounding~\cite{clark1991grounding}
helps distinguish two tasks for the participant and conversational agent:
understanding what a photograph brought to mind and agreeing on a visual change
to execute. In Memologue, the latter included checking the extracted instruction
in an editable confirmation interface before generation. In the turkey case
(Section~\ref{sec:keeping-visual-actions-negotiable}), P9M revised the extracted
``add it'' to restore a subject and qualities already described in conversation
and specify placement. Authorisation therefore involved checking
what the system would act on, as well as deciding whether it should act.
P9M's question about how the agent knew of his interest in fashion
(Section~\ref{sec:conversation-jointly-shaped}) illustrates a further
issue for grounding over time. Even when a personal detail is familiar
to both parties, its source may be unclear to the participant. Across
conversations, people may therefore need ways to check where such
details came from, correct them, and decide whether the agent may use
them again.

Generated versions could also become material for further conversation.
Broekhuijsen et al.~\cite{broekhuijsen2017photouse} place editing within
curating, alongside organising, triaging, and managing photo files.
Wu et al.~\cite{wu2026happy} describe \textit{constructive PhotoUse}, in
which editing gives visual form to remembered experiences and the meanings
and feelings people associate with them. We retain editing's place within
curating and show how it can shape what a photograph brings to mind.
First, discussing an edited photograph could prompt recollections beyond
what the participant initially wanted to depict. P9M added lettering to
a whiteboard to mark his group's first performance. Discussing the edited
photograph led him to recall the group's first song and how they had worked
together (Section~\ref{sec:materialising-conversational-possibilities}).
Second, even when a participant chose to keep only the original, that
photograph could later bring back the experience of trying an edit.
P4F kept none of the generated versions, yet her original photograph still
evoked the pleasure of trying them
(Section~\ref{sec:discussion-later-remembering}). Evaluation can therefore
ask what the photograph later evokes alongside whether the edit fulfilled
its purpose or the participant chose to keep it
(Section~\ref{sec:discussion-design-implications}).

\subsection{Reversible Edits, Continuing Experiences}
\label{sec:discussion-later-remembering}
\label{sec:discussion-later-encounters}

The experiential perspective on GenAI photo editing~\cite{wu2026happy} provides a
starting point for examining how an activity is valued after a decision about its
generated result. Revisiting P4F's original bus-stop photograph
(Section~\ref{sec:encounters-later-remembering}) brought back the enjoyment of
trying edits, even though none of the generated versions was kept. We interpret
this as the same interaction succeeding and failing in different respects: it
produced no edited image she wanted to keep, while contributing something she
valued in later remembering. Such continuing experiences could also be unwelcome:
P11M still described discomfort about his altered face while preferring the
original photograph. Whether these later associations were welcome therefore
mattered to the interaction's value.

Research on photographic meaning helps explain this continuity.
Fawns~\cite{fawns2023cued} connects remembering with photographs to practices of
discussion and interpretation. Photobox showed how renewed engagement with
personal photographs could support reflection and renewed appreciation of a
collection~\cite{odom2014photobox}. Our study brings rejected generative outputs
into this understanding of photographic practice. We distinguish restoring an
image from restoring the person's prior relationship to it: a system can recover
the preferred visual content while the photograph continues to evoke the
experience of trying to change it.

Source monitoring concerns judgments about where remembered content
originated~\cite{johnson1993source}; Clark et al.~\cite{clark2012nonbelieved}
distinguish believing that an event occurred from having an experience of
remembering it. These distinctions encourage attention to how people understand
content alongside how they experience recalling it. In P1F-S7
(Section~\ref{sec:encounters-later-remembering}), P1F called the generated meat a ``memory anchor'' and explicitly attributed it
to Memologue. We interpret this as linking the detail's personal significance
to her part in creating it. Its recognised AI origin coexisted with its prominence in
later remembering: source recognition and the content's place in subsequent
experience remain distinct questions.

Because rejecting an output or returning to an original can still leave
valued or troubling associations when the photograph is revisited, HCI
evaluation needs to consider these continuing experiences alongside whether
the generated result was satisfactory, retained, or recognised as
AI-generated.

\begin{table*}[!tp]
\caption{Expanding the focus of design and evaluation in conversational
GenAI photo editing for everyday remembering.}
\label{tab:design-evaluation-implications}
\Description{Two rows summarise design and evaluation, with columns for the generated
image and for the interaction and later experience. Design includes
specifying changes, generating and choosing versions, offering different ways
to finish a session, revising proposed changes, and retaining parts of the
conversation independently of the image. Evaluation includes whether the edit
fulfilled its purpose, version preference, and recognition of generated
details. It also addresses what the photograph later evokes, even after an
edit was rejected, and whether those associations are welcome.}
\centering
\small
\begin{tabular}{@{}
>{\raggedright\arraybackslash}p{0.12\textwidth}
>{\raggedright\arraybackslash}p{0.32\textwidth}
>{\raggedright\arraybackslash}p{0.48\textwidth}@{}}
\toprule
\textbf{Area} &
\textbf{Attention to the generated image} &
\textbf{Additional attention to the interaction and later experience} \\
\midrule

\textbf{Design} &
Help people specify changes and generate, compare, and choose
photographic versions. &
Support reflection through different ways of finishing a session.
Keep proposed changes open to revision, and let people retain selected
conversational material independently of their photographic choice. \\
\addlinespace[4pt]

\textbf{Evaluation} &
Examine whether the image fulfils editing intentions, which version is
preferred, and how people identify generated details. &
Connect experiences during editing with what the photograph subsequently
evokes, including when generated versions are rejected and whether later
associations are welcome. \\

\bottomrule
\end{tabular}
\end{table*}

\subsection{Designing and Evaluating Conversational GenAI Photo Editing for Everyday Remembering}
\label{sec:discussion-design-implications}

In Memologue, participants could review an edit request drawn from
conversation, see reflective warnings, compare versions of the same
photograph, and return to the original. These features and participants'
experiences with them inform our proposals for supporting people after they
restore the original, saving conversational notes separately, previewing what
will be shared, and specifying edits visually. We did not implement or study
these proposals in Memologue. One implication for evaluation
may also apply to systems that generate supplementary images or stories.
Researchers can examine what people choose to keep and, separately, what
comes to mind when they later revisit their own material and whether those
associations are welcome.

\textbf{Support reflection without requiring a retained edit.}
We propose supporting conversation-only reflection, visual exploration,
keeping an edit, and returning to the original as valid ways to finish a
session. Conversational systems support reflection through questions and
follow-ups~\cite{kocielnik2018reflection,kim2024mindfuldiary},
while generated text and images can become material for further
reflection and interpretation~\cite{song2025exploreself,park2025reimagining}.

An unwelcome edit raises a further question about who decides where the
conversation goes next. Restoring P11M's original portrait changed what was on screen, but the
agent still chose the next question
(Section~\ref{sec:encounters-later-remembering}), and the unwanted
version remained in the library. When an edit causes discomfort,
returning to the original image is only part of recovery. First, rather
than asking another question that pulls attention back to the
photograph, the agent could acknowledge the discomfort, pause, and let
the person decide where to go next. Quiet options could let them
return to an earlier thread (such as ``Return to the rooftop coffee''),
set the photograph aside and continue by voice, or end the session.
Second, restoration could offer an option to hide or discard the
unwelcome version from the library, helping people avoid accidental
re-exposure. Third, with the person's permission, the system could record
which edits proved unwelcome or unsatisfactory for a photograph, using
that record to avoid repeating similar suggestions and to improve
future support.

\textbf{Separate decisions about what to preserve and what to share.}
Choosing a photographic version and choosing what to retain from the
conversation can be separate decisions. StoryTrack associated photographs
with recorded narratives~\cite{balabanovic2000storytelling}, while Pensieve
coupled reminiscence with lightweight recording of the reflections it
prompted~\cite{cosley2012experiences}. Our findings give these practices a
specific role in generative editing: P4F valued the attempts she made while
rejecting every generated version
(Section~\ref{sec:encounters-later-remembering}). A system could let someone
retain the original photograph and separately select a passage of their
own speech or write a note about what the discussion brought to mind.

If someone chooses to share the photograph, what information about the edit
should go with it? Our deployment did not examine sharing, but we propose a
preview in which the sender can check the photograph alongside a brief
description of what changed. For P9M's rehearsal photograph, the note could
simply read, ``The lettering on the whiteboard was added after the photo
was taken.'' How to keep that description with the photograph when someone
shares it again remains an open design question. A visible label or
watermark can flag AI editing,
though a generic label leaves the changed detail unspecified and a
watermark can be cropped out. An embedded edit history can provide more
detail, but it may become separated from the image when the photograph is
shared~\cite{c2pafaq}.

\textbf{Keep proposed changes open to revision.}
Request review can support people in developing what they want a photograph
to express. DesignPrompt makes the input to an image generator inspectable
and editable~\cite{peng2024designprompt}. Jung et al. found that clarification
added cognitive effort and was often described as helping users articulate
intentions, with limited overall differences between asking before and
after generation~\cite{jung2026clarification}. Participants revised extracted
requests before generation, and P8M described review as helping him confirm
what he wanted to change
(Section~\ref{sec:keeping-visual-actions-negotiable}). We propose keeping
the intended change editable before generation and using additional
questions to address unresolved choices~\cite{horvitz1999mixed}.
Pointing or selecting a region can complement a written
instruction~\cite{helbling2024point,shen2026interaction}. Google Photos
supports spoken requests and lets people tap or circle an area for editing
suggestions~\cite{google2025conversationalediting}. In Memologue, participants
reviewed spoken requests as editable text. In 49 of the 57 sessions with edit
requests, participants judged that at least one version realised the intended
change (Section~\ref{sec:interaction-overview}). P4F wanted softer lighting, yet one version also
introduced a Japanese bar. A marked region could specify where to edit, and
a reference photograph could convey the lighting she wanted. Both would be
optional, so clear spoken requests could proceed directly to review
(Section~\ref{sec:keeping-visual-actions-negotiable}).
A warning could identify a
landmark included in a proposed removal, leaving its significance and
whether to proceed for the person to decide. The continuing experiences
discussed in Section~\ref{sec:discussion-later-remembering} give this
participation particular importance: it occurs before the person sees a
generated interpretation of their photograph.

\textbf{Evaluate beyond the editing session.}
Evaluation can follow both the editing activity and what the photograph
subsequently brings to mind. Baumer's reflective informatics directs
attention to how reflection occurs and its role in context, cautioning
against treating desired outcomes as evidence of
reflection~\cite{baumer2015reflective}. Research on user experience over time
likewise shows that the qualities informing people's evaluations can change
with use~\cite{karapanos2009experience}. To evaluate conversational GenAI photo editing for everyday remembering,
we propose connecting participants' evaluations during editing with their
later experiences of the same photograph. Researchers can ask what people
wanted to express and how they experienced the attempts, then follow up on
what the photograph later evoked, how they understood the origins of
remembered details, and whether those associations were welcome. Including
photographs whose generated versions were rejected makes these continuing
experiences part of the evaluation.
Table~\ref{tab:design-evaluation-implications} summarises the proposed
expansion of focus.

\subsection{Limitations and Future Work}
\label{sec:limitations}

This study examined everyday remembering with personal photographs over seven
days among 12 adults aged 21--40 living in Australia, all with prior GenAI
experience. Six of the 12 participants worked in visual or creative occupations,
and seven reported using GenAI daily. The formative workshop drew on five RT practitioners working in
dementia, aged care, and palliative settings. Their experience of
guiding conversations around photographs informed Memologue's
conversational design
(Section~\ref{sec:design-rationale}). Studies with people at other life
stages, in different cultural settings, and with less familiarity with GenAI
could extend our understanding of what people want photographs to express
and how they wish to involve AI in remembering.

Memologue made editing readily available and frequently invited it. Comparing
this approach with editing initiated only by users could clarify how a visual
change becomes relevant during a conversation. The deployment used the Gemini
models available at the time (Appendix~\ref{app:model-configuration}).
A different comparison concerns the material people later revisit. In
Memologue, an edit produced another version of the same personal
photograph. Our finding that revisiting the original could bring a
rejected edit to mind is grounded in this relationship between versions.
A system that generates a separate illustration for a family story would
offer two distinct things to revisit. A follow-up study could ask people
who kept both the photograph and the illustration what each brings to mind.
For those who kept only the photograph, it could ask whether seeing it
again brings back the experience of telling the story with the assistant,
and how they feel about that association.
Longer deployments could also show how these practices develop as generative
editing becomes familiar.

The reflection interviews took place approximately two weeks after the
post-deployment interviews and elicited participants' descriptions of what
their photographs brought to mind. Participants had also reviewed photographs
and versions with us at the end of the deployment, making that interview
another occasion for reflection. Longer follow-up, supported by diaries of
everyday revisiting, could trace how associations persist, fade, or develop
through both ordinary use and participation in research. A further direction
is to examine whether changes to retained photographs coincide with changes
in how the photographed event is remembered. Following recollections of both
the event and the editing process could help distinguish changes in event
recollection from newly formed memories of using AI, and examine how the two
become connected.

\section{Conclusion}
\label{sec:conclusion}

Combining conversation and generative editing opened multiple ways for
participants to engage and re-engage with personal photographs during
everyday remembering. Informed by a workshop with reminiscence therapy practitioners,
we developed Memologue and studied its use by 12 adults with their own
photographs over seven days. Participants selectively connected conversation
with editing, reviewing and sometimes revising proposed instructions before
authorising visual changes. What a photograph later brought to mind could
include experiences of these activities, whether or not an edited version
was kept. Some generated details remained prominent even when participants
recognised them as AI-produced.

These findings suggest broadening the design and evaluation of
conversational GenAI photo editing for remembering beyond image retention to people's continuing engagement with a photograph. We propose that systems support people in
deciding what, if anything, becomes a visual change; keep proposed changes
and alternative versions inspectable and reversible; and allow a session
to end in conversation alone, after visual exploration, with a retained
edit, or with a return to the original. Evaluation of such systems should
attend not only to whether an edit fulfils its intended change, is preferred,
or is retained, but also to what the photograph later brings back from the
interaction and whether those associations are welcome. A generated image
may be discarded; the experience of making it can remain part of what the
photograph brings back.

\begin{acks}
We extend our deepest gratitude to all participants who volunteered to take
part in our study. We thank Associate Professor Winnie Sun of Ontario Tech
University for helping recruit practitioners for the workshop, and Zehua He
and Xinyu Chi for helping recruit participants for the field deployment.

During the preparation of this work,
the authors used ChatGPT 5.6 and Claude Opus 5 to improve the readability and
language of the final draft. After using these tools, the authors reviewed and
edited the content as needed and take full responsibility for the content of
the published article.
\end{acks}

\providecommand{\showISBNx}[1]{ISBN~#1.}
\bibliographystyle{ACM-Reference-Format}
\bibliography{references}

\clearpage
\appendix

\section{Memologue Runtime and Interaction Specification}
\label{app:system-specification}

\subsection{Model and Runtime Configuration}
\label{app:model-configuration}

Table~\ref{tab:model-configuration} reports the configurations used during the
June--August 2026 deployment. The provider-maintained \textit{Gemini Flash
Latest} alias was not pinned to an underlying release. We did not set custom
sampling parameters and therefore used provider defaults.

\begin{table}[!htbp]
\caption{Model and runtime configuration used in Memologue.}\label{tab:model-configuration}
\Description{Three rows pair system functions with model configurations and runtime
inputs. Live voice conversation used Gemini 3.1 Flash Live Preview with the
Puck voice, microphone audio, the active photograph, optional profile
information, photograph-specific context, and recent conversation. Context
and edit-request extraction used Gemini Flash Latest with participant text
and no photograph. Photo editing used Gemini 3 Pro Image Preview with the
active photograph and the participant-reviewed, confirmed request.}
\centering
\small
\setlength{\tabcolsep}{2pt}
\renewcommand{\arraystretch}{1.12}
\begin{tabular}{@{}
>{\raggedright\arraybackslash}p{0.228\linewidth}
>{\raggedright\arraybackslash}p{0.258\linewidth}
>{\raggedright\arraybackslash}p{0.473\linewidth}@{}}
\toprule
\textbf{Function} & \textbf{Configuration} & \textbf{Runtime input} \\
\midrule
Live voice conversation &
    \textit{Gemini 3.1 Flash Live Preview}; Puck voice &
    Streaming microphone audio, the active photograph, optional profile
    information, photograph-specific context, and recent conversation. \\
\addlinespace[2pt]
    Context extractor and edit-request extractor &
    \textit{Gemini Flash Latest} (provider-maintained alias) &
    Participant transcript text for photograph-context extraction, or the
    current utterance for edit-request extraction and risk tagging. The
    photograph was not provided to either extractor. \\
\addlinespace[2pt]
    Photo editing &
    \textit{Gemini 3 Pro Image Preview} &
    The active photograph and the edit request after participant review and
    confirmation. \\
\bottomrule
\end{tabular}
\end{table}

\subsection{Conversational Wording and Question Repertoire}
\label{app:conversation-specification}

\subsubsection{Specified Conversational Wording}
\label{app:specified-questions}

Memologue used fixed or enumerated wording at transitions where consistency
mattered. Table~\ref{tab:specified-questions} lists all such questions and
utterances in the deployed conversational flow.

\begin{table}[!tp]
\caption{Specified conversational wording in Memologue.}\label{tab:specified-questions}
\Description{Nine rows give the agent's wording for opening a new photograph, resuming
without usable history, inviting an edit, presenting an edited version,
returning from the questionnaire, cancelling an edit, keeping the current
version, and switching to the original or an edited version. The prompts
invite recollection or an optional change, acknowledge cancellation, or ask
what the person notices or feels about the version on screen.}
\centering
\small
\setlength{\tabcolsep}{2pt}
\renewcommand{\arraystretch}{1.08}
\begin{tabular}{@{}
>{\raggedright\arraybackslash}p{0.236\linewidth}
>{\raggedright\arraybackslash}p{0.74\linewidth}@{}}
\toprule
\textbf{Mode or event} & \textbf{Wording} \\
\midrule
New photograph &
    ``Hi, thank you for sharing this photo with me.'' followed by
    ``What memories does this photo bring to mind?'' The base policy also
    permitted ``Could you share a memory this photo brings to mind?'' \\
\addlinespace[2pt]
    Resumed session without usable history &
    ``What comes to mind when you look at this photo?'' \\
\addlinespace[2pt]
    Neutral edit invitation &
    ``Would you like to change anything in this photo?'' or
    ``Is there anything you would like to change in this photo?'' \\
\addlinespace[2pt]
    Edited version ready &
    ``The edited photo is ready. How does this edited photo feel to you?'' \\
\addlinespace[2pt]
    Return from post-session questionnaire &
    ``Is there anything else you would like to talk about?'' \\
\addlinespace[2pt]
    Cancelled edit &
    A short acknowledgement such as ``No problem, we'll keep the photo as it
    is,'' followed by one question returning to the experience being discussed. \\
\addlinespace[2pt]
    Keep current version &
    ``Let's stay with this version for now. What do you notice most as you
    look at it?'' \\
\addlinespace[2pt]
    Switch to the original &
    ``What do you notice now that we're back here?'' \\
\addlinespace[2pt]
    Switch to an edited version &
    ``What do you notice now that we're back here?'',
    ``How does this version sit with you now?'', or
    ``What brings you back to this version?'' \\
\bottomrule
\end{tabular}
\end{table}

\subsubsection{Model-Generated Question Repertoire}
\label{app:generated-question-repertoire}

Other questions were generated within the complete prompt-defined repertoire
in Table~\ref{tab:generated-question-repertoire}. Their wording varied with the
photograph-specific context and the participant's latest contribution.

\begin{table}[!tp]
\caption{Permitted scope for model-generated questions.}\label{tab:generated-question-repertoire}
\Description{Five rows describe the kinds of questions allowed when establishing context,
deepening the conversation, resuming with history, following an edit, or
closing. Questions can cover the event and its setting, feelings, personal
significance, other people's recollections, and previously unexplored
details. After an edit, the agent returns to the experience behind the
photograph after at most two turns about appearance. Two consecutive brief or
flat responses can prompt the agent to move towards closing.}
\centering
\small
\setlength{\tabcolsep}{2pt}
\renewcommand{\arraystretch}{1.08}
\begin{tabular}{@{}
>{\raggedright\arraybackslash}p{0.213\linewidth}
>{\raggedright\arraybackslash}p{0.763\linewidth}@{}}
\toprule
\textbf{Stage or mode} & \textbf{Permitted question scope} \\
\midrule
Context elicitation &
    What was happening; when and where the experience occurred; who was
    involved when relevant; and how the moment felt. The place question could
    use ``Where did the moment you are recalling take place?'' Questions about
    information already provided were skipped. \\
\addlinespace[4pt]
    Deepening &
    What happened next or what else came back; how it felt to look at the
    photograph now; whether the participant had discussed it with others or
    who else remembered it; which part mattered most; and where the photograph
    appeared in everyday life. \\
\addlinespace[4pt]
    Resumed session with history &
    One fresh question connected to a known detail or an aspect not previously
    explored. The first turn could ask which part of the photograph, moment, or
    recollection the participant wished to stay with. \\
\addlinespace[4pt]
    Post-edit follow-up &
    What the participant noticed in the selected version and how it sat with
    what they had described, followed by a return to the experience behind the
    photograph after no more than two turns about visual appearance. \\
\addlinespace[4pt]
    Closing &
    One gentle question about whether the participant wished to close when the
    conversation felt complete. After two consecutive short or flat responses,
    the agent could also steer the conversation towards closing. \\
\bottomrule
\end{tabular}
\end{table}

Across stages, the conversational agent was instructed to ask exactly one
question per turn. It prioritised continuity with the latest response, then an
anchor already mentioned, and finally an unexplored aspect.
During context elicitation, the agent was instructed to ask up to two
natural follow-ups per photograph: one after the participant's first
substantive answer and, optionally, one between later context questions.
The base policy stated that ``the photo is a cue, never the memory
itself'' and that ``events happened and photos were taken; memories come
back.''

\subsection{Guarded Transitions}
\label{app:guarded-transitions}

The prompt policies shaped model-generated conversation, while the interface
controller determined when consequential transitions became available
(Table~\ref{tab:guarded-transitions}). Sufficient context required a
description of what was happening, when it occurred, how it felt, and either
who was involved or where it took place.

\begin{table*}[!tp]
\caption{Main guarded transitions in Memologue.}\label{tab:guarded-transitions}
\Description{Seven rows pair interaction transitions with their conditions and the
system's response. An editing invitation requires sufficient context and at
least two participant turns in a new session, or at least three turns after
resumption. An explicit visual request opens a review screen. Sensitive
details or a photograph described as at least five years old can trigger a
warning. After generation, conversation resumes with the edited version and
existing context. Optional closing suggestions can appear seven or more
participant turns after resumption once editing has been offered or used, or
three or more turns after an edit.}
\centering
\small
\setlength{\tabcolsep}{4pt}
\begin{tabular}{@{}
>{\raggedright\arraybackslash}p{0.151\linewidth}
>{\raggedright\arraybackslash}p{0.428\linewidth}
>{\raggedright\arraybackslash}p{0.386\linewidth}@{}}
\toprule
\textbf{Transition} & \textbf{Guard} & \textbf{Memologue action} \\
\midrule
New-session invitation &
    At least two participant turns, sufficient context, and no existing edit
    invitation or edit in progress. &
    Queued one neutral edit invitation for the Gemini Live model. \\
    Edit invitation after resuming &
    At least three participant turns after resuming and no edit already pending. &
    Queued one neutral edit invitation without restarting context elicitation. \\
    Participant-initiated editing &
    The participant expressed a clear visual edit request at any point. &
    Paused the voice interaction and displayed the request-review interface before
    sending the confirmed request to the image model. \\
    Reflective warning &
    The request involved a face, body, landmark, signage or readable text, or
    date/time information; or the participant's description placed the photograph
    at least five years in the past. &
    Added one or more warning cards to the request-review interface. \\
    Post-edit reflection &
    An edited version was generated successfully. &
    Opened a new Gemini Live session with the edited image and carried the
    existing conversation context forward. \\
    Close suggestion after resuming &
    At least seven participant turns after resuming, once editing had been offered
    or used. &
    Displayed a non-blocking suggestion to close; the participant could continue. \\
    Post-edit close suggestion &
    At least three participant turns after an edit. &
    Displayed the same non-blocking suggestion without ending the session. \\
\bottomrule
\end{tabular}
\end{table*}

\section{Study Materials and Analysis Rules}
\label{app:study-materials}

\subsection{Workshop Practitioners}
\label{app:workshop-practitioners}

Table~\ref{tab:workshop-practitioners} summarises the professional roles and
experience of the five workshop practitioners.

\begin{table}[!htbp]
\caption{Professional backgrounds of the workshop practitioners.}\label{tab:workshop-practitioners}
\Description{Five rows give each workshop practitioner's professional role and years of
experience. E1 was a nurse researcher, and E2 and E3 were nurse
practitioners, each with at least 20 years of experience. E4 and E5 were
registered nurses, each with at least 10 years of experience.}
\centering
\small
\setlength{\tabcolsep}{3pt}
\renewcommand{\arraystretch}{1.1}
\begin{tabular}{@{}
>{\raggedright\arraybackslash}p{0.117\linewidth}
>{\raggedright\arraybackslash}p{0.30\linewidth}
>{\raggedright\arraybackslash}p{0.525\linewidth}@{}}
\toprule
\textbf{Expert} & \textbf{Professional role} & \textbf{Years of professional experience} \\
\midrule
E1 & Nurse researcher & 20+ \\
E2 & Nurse practitioner & 20+ \\
E3 & Nurse practitioner & 20+ \\
E4 & Registered nurse & 10+ \\
E5 & Registered nurse & 10+ \\
\bottomrule
\end{tabular}
\end{table}

\subsection{Onboarding Questions}
\label{app:onboarding-questions}

The onboarding interface asked four questions:
\begin{itemize}
  \item ``What should I call you?''
  \item ``How would you describe yourself in one or two sentences?''
  \item ``What are your hobbies or activities you enjoy?''
  \item ``What kinds of photos do you usually take?''
\end{itemize}

\subsection{Post-session Questionnaire}
\label{app:post-session-questionnaire}

After every session, participants answered:
\begin{itemize}
  \item ``In this session, what did the AI feel like to you? Please describe it
  in your own words.''
  \item ``Did any question, warning, or moment make you pause, or help you
  notice something new about this photo or about what you remember? Why?''
\end{itemize}
A final question reflected whether an edit had been made:
\begin{itemize}
  \item After editing: ``How did the edited version feel compared with the
  original?''
  \item Without editing: ``You left the photo unchanged this time. What made
  you keep it as it is?''
\end{itemize}

\subsection{Operational Counting and Coding Rules}
\label{app:counting-rules}

Each analysed session contained at least one turn from each speaker. We
counted nonempty contributions as turns after merging adjacent participant
transcription fragments and excluded questionnaire responses. We counted
each day on which a participant started a new session once for that
participant. For returns, we counted both individual resumptions and
distinct sessions resumed. Each presentation of a request for review counted
once, including repeats and cancellations. We marked a request as revised
if its text changed during that review. Edited-version counts excluded
originals. A manual switch counted when a participant selected a different
saved version. Iterative sessions could include both fulfilling and
unsatisfactory versions, independently of later version preferences.

We coded a session as opening with an editing or practical task when the participant
raised that task in their first substantive contribution.

We counted each session once when classifying goal origin. An editing goal
could draw on conversation before the first edit or on discussion after an
earlier edit. If no goal drew on preceding conversation, we distinguished
unrelated requests from goals participants brought to the session or carried
over from earlier attempts. For sessions with at least one version that
fulfilled the intended change, we classified activity across the post-edit
interaction. We first checked for continued reflection, then for further
editing or version navigation, and assigned remaining sessions to appraisal
or ending. We checked conversation--edit--reflection sequences against the
order of the relevant conversation, request, generation, and subsequent
reflection.

We reviewed candidate participant questions in their conversational context,
grouping them as managing the interaction or seeking information, explanations,
or evaluations. We recorded action requests separately and excluded rhetorical
and self-directed questions, incomplete fragments, and transcription noise.

\onecolumn
\section{Reflection Interview Summary}
\label{app:reflection-outcomes}

Table~\ref{tab:reflection-outcomes} brings together the photograph-specific
material discussed in Section~\ref{sec:encounters-later-remembering}, alongside
additional cases from the reflection interviews.

\begin{table}[!htbp]
\caption{Photo-specific reflections across 12 participants, comprising 19 deployment
cases and one separately marked case of interval use. No photographs were shown
in the reflection interviews. Version preferences and source attributions reflect
participants' reports; appraisals concern their later associations or experiences.}
\label{tab:reflection-outcomes}
\Description{Photo-specific reflections from 12 participants, covering 19 deployment cases
and one separately marked case from the interval between interviews. Columns
give the photo session, requested edit, version first recalled, version
preference, source attribution, later association, and appraisal. Across the
19 deployment cases, participants preferred the original in 10 and an edited
version in nine. An edited version came to mind first in 15 cases. Later
associations were welcome in 14 cases, mixed in three, and unwelcome in two.
No photographs were shown during the reflection interviews.}
\centering
\small
\setlength{\tabcolsep}{2.25pt}
\renewcommand{\arraystretch}{1.15}
\begin{tabular}{@{}
>{\raggedright\arraybackslash}p{0.091\linewidth}
>{\raggedright\arraybackslash}p{0.154\linewidth}
>{\raggedright\arraybackslash}p{0.083\linewidth}
>{\raggedright\arraybackslash}p{0.101\linewidth}
>{\raggedright\arraybackslash}p{0.176\linewidth}
>{\raggedright\arraybackslash}p{0.220\linewidth}
>{\raggedright\arraybackslash}p{0.107\linewidth}@{}}
\toprule
\textbf{Photo session} & \textbf{Requested edit} & \textbf{Version first recalled} & \textbf{Version preference} & \textbf{Source attribution} & \textbf{Later association} & \textbf{Appraisal}\\
\midrule
P1F-S7 & Add grilled meat to plate & Edited & Edited & Identifies AI-added meat & Generated meat as a memory anchor & Welcome\\
\addlinespace[1.6pt]
P2F-S1 & Brighten meal photograph & Edited & Edited & Identifies app-edited version & Edited meal image comes to mind & Welcome\\
\addlinespace[1.6pt]
P2F-S2 & Reveal Opera House; adjust scale and lights & Edited & Edited & Identifies app-edited version & Successful editing and the app's help & Welcome\\
\addlinespace[1.6pt]
P2F-S3 & Improve clarity and brighten faces & Edited & Edited & Recognises recalled version as AI-edited & Edited concert image comes to mind & Welcome\\
\addlinespace[1.6pt]
P3F-S3 & Brighten shaded area & Edited & Edited & Distinguishes original and AI-edited versions & Edited image; new restaurant photos prompt reuse & Welcome\\
\addlinespace[1.6pt]
P4F-S2 & Brighten and soften/warm lighting & Edited & Original & Identifies AI-added Japanese bar & Original brings back conversation and editing attempts & Welcome\\
\addlinespace[1.6pt]
P5F-S1 & Recolour flower clip; remove background person & Edited & Original & Distinguishes original and AI-edited versions & Edited portrait comes to mind & Mixed\\
\addlinespace[1.6pt]
P5F-S2 & Remove earphones; slim face & Original & Original & Distinguishes original and AI-edited versions & Original selfie comes to mind & Welcome\\
\addlinespace[1.6pt]
P5F-S3 & Recolour background and top; shorten shorts & Edited & Original & Distinguishes original and AI-edited versions & Edited cafe portrait comes to mind & Welcome\\
\addlinespace[1.6pt]
P6F-S2 & Add Brazilian flag and stars & Original & Original & Distinguishes original from edited & Original photograph and its meaning & Welcome\\
\addlinespace[1.6pt]
P6F-S4 & Add hand-drawn arms with biceps & Edited & Original & Describes abnormal generated arms & Strange arms alongside valued original feelings & Mixed\\
\addlinespace[1.6pt]
P7M-S4 & Remove bicycles & Edited & Edited & Distinguishes original and AI-edited versions & Revisiting road recalls app use and brief calm & Welcome\\
\addlinespace[1.6pt]
P8M-S3 & Remove background people & Original & Edited & Attributes removals to app & Remembers satisfactory people removal & Welcome\\
\addlinespace[1.6pt]
P9M-S2 & Remove face masks in group portrait & Edited & Original & Distinguishes original and AI-edited versions & Edited group portrait comes to mind & Unwelcome\\
\addlinespace[1.6pt]
P9M-S3 & Add first-performance text to whiteboard & Edited & Edited & Distinguishes original and AI-edited versions & Edited rehearsal-room photograph comes to mind & Welcome\\
\addlinespace[1.6pt]
P9M-S5 & Add Thanksgiving turkey to table & Edited & Original & Distinguishes original and AI-edited versions & Edited Thanksgiving photograph comes to mind & Welcome\\
\addlinespace[1.6pt]
P10M-S2 & Crop studio photograph & Original & Original & Distinguishes original and AI-edited versions & Original studio photograph comes to mind & Mixed\\
\addlinespace[1.6pt]
P11M-S5 & Remove glasses & Edited & Original & Attributes changed face to editing & Face unlike self remains uncomfortable & Unwelcome\\
\addlinespace[1.6pt]
P11M\newline Interval use & Restyle building as Minecraft & Edited & Both & Distinguishes later fictional addition & Imagines building it in the game & Welcome\\
\addlinespace[1.6pt]
P12M-S2 & Add frame to TV photograph & Edited & Edited & Frame as later presentation change & Game recollection and a memento for display & Welcome\\
\bottomrule
\end{tabular}
\par\smallskip
\raggedright \textit{Note.} Both indicates a preference to keep the original and an
edited version. The Minecraft case concerns an additional editing interaction
reported during the two-week interval and is separate from the 19 deployment cases.
\end{table}

\end{document}